\documentclass[12pt,oneside,reqno,american]{amsart}
\usepackage[T1]{fontenc}
\usepackage[utf8]{inputenc}
\usepackage{amsbsy}
\usepackage{amstext}
\usepackage{amsthm}
\usepackage{amssymb}
\usepackage{xargs}[2008/03/08]

\makeatletter
\numberwithin{equation}{section}
\numberwithin{figure}{section}
\numberwithin{table}{section}
\theoremstyle{plain}
\newtheorem{thm}{\protect\theoremname}[section]
\theoremstyle{plain}
\newtheorem{lem}[thm]{\protect\lemmaname}
\theoremstyle{plain}
\newtheorem{assumption}[thm]{\protect\assumptionname}
\theoremstyle{remark}
\newtheorem{rem}[thm]{\protect\remarkname}
\theoremstyle{definition}
\newtheorem{defn}[thm]{\protect\definitionname}
\theoremstyle{plain}
\newtheorem{prop}[thm]{\protect\propositionname}

\usepackage{mathtools}
\usepackage{hyperref}

\usepackage[T1]{fontenc}
\usepackage{Alegreya}
\usepackage[stix2,scaled=0.96]{newtxmath}%
\usepackage[cal=boondoxo,bb=boondox,frak=boondox,scaled=1.10]{mathalfa}%
\usepackage[scaled=.9]{rsfso}

\usepackage{xcolor}
\usepackage{float}
\usepackage{tikz}
\usetikzlibrary{arrows.meta,positioning}
\let\caron\v
\makeatletter
\@namedef{subjclassname@2000}{\textup{2020} Mathematics Subject Classification}
\makeatother
\usepackage{tcolorbox}
\tcbuselibrary{skins,breakable}
\newtcolorbox{detailsbox}{enhanced jigsaw,breakable,parbox=false,colback=blue!3!white,colframe=blue!55!white,boxrule=0.6pt,arc=2mm,left=5pt,right=5pt,top=4pt,bottom=4pt,before skip=10pt,after skip=10pt}

\makeatother

\usepackage{babel}
\providecommand{\assumptionname}{Assumption}
\providecommand{\definitionname}{Definition}
\providecommand{\lemmaname}{Lemma}
\providecommand{\propositionname}{Proposition}
\providecommand{\remarkname}{Remark}
\providecommand{\theoremname}{Theorem}

\begin{document}

\global\long\def\ga{\alpha}%
\global\long\def\gb{\beta}%
\global\long\def\ggm{\gamma}%
\global\long\def\go{\omega}%
\global\long\def\gs{\sigma}%
\global\long\def\gd{\delta}%
\global\long\def\vph{\phi}%
\global\long\def\gl{\lambda}%

\global\long\def\eps{\varepsilon}%

\global\long\def\ol#1{\overline{#1}}%

\global\long\def\v#1{\boldsymbol{#1}}%

\global\long\def\dee#1{\mathop{d#1}}%

\newcommandx\parder[2][usedefault, addprefix=\global, 1=]{\frac{\partial#2}{\partial#1}}%

\global\long\def\reals{\mathbb{R}}%

\global\long\def\rthree{\reals^{3}}%

\global\long\def\les{\leqslant}%
\global\long\def\ges{\geqslant}%

\global\long\def\from{\colon}%
\global\long\def\tto{\longrightarrow}%

\global\long\def\abs#1{\left|#1\right|}%

\global\long\def\diver{\mathop{\textrm{\textup{div}}}}%

\global\long\def\half{\frac{1}{2}}%

\global\long\def\empt{\varnothing}%

\global\long\def\resto#1{|_{#1}}%

\global\long\def\norm#1{\|#1\|}%

\global\long\def\dA{\dee A}%

\global\long\def\dV{\dee V}%

\global\long\def\eps{\varepsilon}%

\global\long\def\body{\mathcal{B}}%

\global\long\def\bdry{\partial}%

\global\long\def\linf{L^{\infty}}%

\global\long\def\lp#1{L^{#1}}%

\title[Hyperstresses as Radon\textendash Nikodym Derivatives]{Consistent Force Systems: Hyperstresses as Radon\textendash Nikodym
Derivatives}
\author{Vladimir Gol'dshtein}
\address{Department of Mathematics, Ben-Gurion University of the Negev, P.O.
Box 653, Beer-Sheva 8410501, Israel}
\email{vladimir@bgu.ac.il}
\author{Francesco dell'Isola}
\address{DICEAA (Department of Civil, Construction-Architectural and Environmental
Engineering) and International Research Center M\&MoCS, University
of L'Aquila, Piazzale Ernesto Pontieri, Monteluco di Roio, 67100 L'Aquila,
Italy}
\address{CNRS Fellow, Laboratoire de Mécanique Paris-Saclay (LMPS), École Normale
Supérieure Paris-Saclay, 4 Avenue des Sciences, 91190 Gif-sur-Yvette,
France}
\email{francesco.dellisola@univaq.it}
\author{Reuven Segev}
\address{Department of Mechanical Engineering, Ben-Gurion University of the
Negev, P.O. Box 653, Beer-Sheva 8410501, Israel}
\email{rsegev@post.bgu.ac.il}
\date{December 28, 2026}
\begin{abstract}
A force system on a body assigns a force to each of its subbodies.
The forces are continuous linear functionals on virtual velocity fields
of class $C^{r}$ in $\mathbb{R}^{3}$, and equilibrium is not assumed. It
is known that additivity on disjoint subbodies, continuity under set-theoretic
limits and boundedness are equivalent to the representation of a force
system by unique hyperstress measures \cite{SdB91}. We show that
the hyperstress fields, the Radon\textendash Nikodym derivatives of
the absolutely continuous parts of these measures, are determined
pointwise by the forces for every order $r$. At almost every point,
each component of the hyperstress is the limit of the force on a small
ball, acting on a monomial velocity field centered at the point, divided
by the volume of the ball. The hyperstress measures are absolutely
continuous if and only if the forces on subbodies of small volume
are uniformly small, and their densities are bounded if and only if
the forces are bounded by the volume. It is sufficient to verify these
conditions on polynomial velocity fields. If the forces act on velocity
fields with compact support as a bounded body force, the second condition
is equivalent to the quasi-balance of power for the contact part of
the forces. As an application, we show that for a bounded body force
and surface tractions, the Cauchy postulate with a continuous traction,
together with a bound of the net surface force by the volume, is equivalent
to the existence of a continuous stress with a bounded divergence
and a bounded self-force density, the part of the force that is not
balanced. A membrane and a second-grade material illustrate force
systems that are induced by a stress or a hyperstress but cannot be
given by body forces and tractions.
\end{abstract}

\maketitle

\section{Introduction}

In the classical approach to stress theory, the force on a subbody
$\mathcal{P}$ of a body is given by a body force density $\v b$
and a surface traction $\v t_{\mathcal{P}}$ on the boundary,
\begin{equation}
\v F(\mathcal{P})=\int_{\mathcal{P}}\v b\dV+\int_{\bdry\mathcal{P}}\v t_{\mathcal{P}}\dA.\label{eq:classical}
\end{equation}
Under the Cauchy postulate, $\v t_{\mathcal{P}}(x)=\v t(x,\v n(x))$,
where $\v n$ is the outward unit normal, and under the balance of
forces, Cauchy's theorem gives a stress tensor $\gs$ with $\v t(x,\v n)=\gs(x)\v n$
and $\v b=-\diver\gs$ \cite{Nol59,TT60,GM76}. Noll \cite{Nol59}
and Gurtin and Williams \cite{GW67} replaced the Cauchy postulate
by assumptions on the interactions between pairs of subbodies, among
them bounds by the area of the common boundary and by the volume,
and the subsequent literature weakened the regularity of the bodies
and of the stress considerably \cite{GM76,GWZ86,Sil85,Sil91,DMM99}.

A different approach was proposed in \cite{Seg86,SdB91}. A force
on a subbody $\mathcal{P}$ is a continuous linear functional $F_{\mathcal{P}}$
on virtual velocity fields of class $C^{r}$, the value of which is
interpreted as virtual power. A single such functional is represented
by measures, but the representation is not unique. A force system
is a collection $\{F_{\mathcal{P}}\}$ of such functionals, one for
each subbody. In \cite{SdB91}, it was shown that a force system is
represented by a unique collection of hyperstress measures if and
only if it is additive on disjoint subbodies, continuous under set-theoretic
limits of subbodies and bounded. In this setting, equilibrium is not
assumed, the hyperstresses may be as irregular as measures, and the
results hold for continuum mechanics of any order $r$. For $r=1$,
the hyperstress consists of a self-force, the part of the force that
is not balanced, and a stress.

A complementary approach, in the spirit of Cauchy, was developed in
\cite{dIS97,dIMS16}. The power of the contact interactions on a subbody
is assumed to be bounded, for each virtual velocity field, by a multiple
of the volume, a property called \emph{quasi-balance of power}, and
the tetrahedron argument is extended to surface, edge and wedge interactions
of higher order. The equivalence of this postulation with the one
based on the principle of virtual power is reviewed in \cite{dISDC15}.
The two approaches concern different aspects of the same structure.
In \cite{SdB91}, the existence and the uniqueness of the hyperstresses
are obtained without hypotheses on the contact interactions, whereas
\cite{dIS97,dIMS16} determine how the contact interactions depend
on the form of the boundary. The volume bounds used below relate the
two approaches (Propositions~\ref{prop:polynomial} and~\ref{prop:contactpart}
and Remark~\ref{rem:contactpower}).

The present note revisits these consistency conditions in $\rthree$
and adds the step that relates the hyperstress measures to hyperstress
fields. The tool is the Radon\textendash Nikodym theorem. We determine
the conditions on the force system under which the hyperstress measures
are absolutely continuous with respect to the Lebesgue volume measure,
so that their Radon\textendash Nikodym derivatives are hyperstress
fields, and we relate these conditions to the classical form (\ref{eq:classical}).
The central result is a formula that expresses the hyperstress fields,
for every order $r$, as limits of forces on small balls.

\emph{The hyperstress fields as limits of forces.} Let $\{F_{\mathcal{P}}\}$
be a consistent force system of any order $r$. The Radon\textendash Nikodym
derivative $S_{p\ga}$ of the absolutely continuous part of the hyperstress
measure $\gs_{p\ga}$ is
\begin{equation}
S_{p\ga}(x)=\lim_{\rho\to0}\frac{F_{B_{\rho}(x)}(\v w_{p\ga}^{x})}{V(B_{\rho}(x))},\qquad\v w_{p\ga}^{x}(y)=\frac{(y-x)^{\ga}}{\ga!}\,\v e_{p},\label{eq:intro-general}
\end{equation}
for almost every $x$ (Theorem~\ref{thm:pointwise}). Here, $B_{\rho}(x)$
is the closed ball of radius $\rho$ about $x$, $\ga=(\ga_{1},\ga_{2},\ga_{3})$
is a multi-index with $\abs{\ga}=\ga_{1}+\ga_{2}+\ga_{3}\les r$,
$(y-x)^{\ga}=(y_{1}-x_{1})^{\ga_{1}}(y_{2}-x_{2})^{\ga_{2}}(y_{3}-x_{3})^{\ga_{3}}$
and $\ga!=\ga_{1}!\ga_{2}!\ga_{3}!$. For $r=1$, in particular, the
stress at $x$ is
\begin{equation}
\gs_{pi}(x)=\lim_{\rho\to0}\frac{F_{B_{\rho}(x)}\big((y_{i}-x_{i})\v e_{p}\big)}{V(B_{\rho}(x))}\label{eq:intro-pointwise}
\end{equation}
for almost every $x$. For $r=2$, let $H_{pij}=H_{pji}$ be the densities
that act on the second derivatives, so that the corresponding part
of the virtual power is $\int_{\mathcal{P}}H_{pij}w_{p,ij}\dV$. Then,
\begin{equation}
H_{pij}(x)=\frac{1}{2}\lim_{\rho\to0}\frac{F_{B_{\rho}(x)}\big((y_{i}-x_{i})(y_{j}-x_{j})\v e_{p}\big)}{V(B_{\rho}(x))}\label{eq:intro-second}
\end{equation}
for almost every $x$, with no summation over $i$ and $j$ on the
right.

Thus, each component of the hyperstress, of every order up to $r$,
is the virtual power per unit volume of the forces on a small ball
for a velocity field that is adapted to this component. The formula
uses only the consistency of the force system. It requires neither
equilibrium nor assumptions on the form of the contact interactions.
If the densities are continuous, it holds at every interior point.

The other main results are the following.
\begin{itemize}
\item A real or vector valued set function on subbodies which is additive,
continuous and bounded extends uniquely to a Borel measure (Theorem~\ref{thm:extension},
from \cite{SdB91}). If, in addition, it is bounded by a constant
times the volume, the measure is absolutely continuous and its Radon\textendash Nikodym
derivative is bounded (Theorem~\ref{thm:RN-set}).
\item A consistent force system of order $r$ has absolutely continuous
hyperstress measures if and only if the forces on subbodies of small
volume are uniformly small (Theorem~\ref{thm:ac}). Its hyperstress
densities are bounded if and only if $\abs{F_{\mathcal{P}}(\v w)}\les K\,V(\mathcal{P})\norm{\v w}_{r,\mathcal{P}}$
(Theorem~\ref{thm:bounded}). In both cases, it is sufficient to
verify the condition on polynomial velocity fields of degree at most
$r$, without uniformity in the field (Proposition~\ref{prop:polynomial}).
Thus, the second condition is equivalent to an inequality of the form
of the quasi-balance of power \cite{dIS97,dIMS16}, imposed on the
total power and only for polynomial velocity fields of degree at most
$r$. If the forces act on velocity fields with compact support as
a bounded body force, the second condition is also equivalent to the
quasi-balance of power for the contact part of the forces (Proposition~\ref{prop:contactpart}).
\item As an application, we consider a force system of the form (\ref{eq:classical})
with a bounded body force. The Cauchy postulate with a continuous
traction and the bound $\abs{\int_{\bdry\mathcal{P}}\v t_{\mathcal{P}}\dA}\les K\,V(\mathcal{P})$
are equivalent to the representation by a bounded self-force density
$\v r$ and a continuous stress $\gs$ whose divergence is bounded
(Theorem~\ref{thm:classical}). Equilibrium is not used, and $\v b=\v r-\diver\gs$.
The self-force density $\v r$ is the density of the resultant force,
the part of the force system that is not balanced, and it vanishes
if and only if the forces are balanced on every subbody.
\end{itemize}
The last result is a version of Cauchy's theorem without the balance
of forces. The volume bound on the net surface force is the condition
that makes the net surface force a measure that is absolutely continuous
with respect to the Lebesgue volume measure, and its Radon\textendash Nikodym
derivative is $\diver\gs$. In this sense, Cauchy's theorem appears
as a Radon\textendash Nikodym theorem combined with the linearity
of the traction in the normal.

Parts of this result have antecedents. The volume bound is the quasi-balance
of contact forces, attributed in \cite{dIS97} to Noll and Virga \cite{NV90},
and in \cite{dIS97} the dependence of the traction on the normal
alone and the existence of a continuous stress tensor are deduced
from it in the absence of edge forces. In \cite{DP14}, the Radon\textendash Nikodym
theorem gives the density of the net contact force, and a \emph{pseudobalance}
equation identifies this density, up to the sign convention, with
the divergence of the stress, also without the balance of forces.
In \cite{MM03}, a bound of the power of the contact forces by the
velocity and its gradient gives a stress whose divergence is a measure,
for almost every subbody of finite perimeter. The contribution of
Theorem~\ref{thm:classical} consists in the combination of smooth
subbodies only, the converse implication, the presence of the self-force
and the equivalence with a representation of the virtual power.

The note is organized as follows. Section~\ref{sec:setting} introduces
subbodies, the field of sets they approximate and the notation. Section~\ref{sec:setfunctions}
deals with set functions on subbodies. Section~\ref{sec:forcesystems}
recalls the consistency conditions of \cite{SdB91} for force systems
of order $r$, and Section~\ref{sec:RN} identifies the hyperstress
fields as Radon\textendash Nikodym derivatives. Section~\ref{sec:classical}
applies the results to the classical case of force systems given by
body forces and tractions. Section~\ref{sec:examples} presents a
membrane and a second-grade material, for which the hyperstress measures
are singular or the Cauchy postulate fails, and Section~\ref{sec:concl}
contains some remarks, including the analogous statements for the
charge systems of electrostatics \cite{GMS26a}. Appendix~\ref{app:polyhedra}
contains the proof of Lemma~\ref{lem:polyhedra}, the approximation
of convex polyhedra by smooth convex subbodies.

\section{Setting and notation}

\label{sec:setting}

\textbf{Bodies and subbodies.} Throughout, a body is a compact $3$-dimensional
submanifold of $\rthree$ with smooth boundary. A subbody of a body
$\body$ is a body contained in $\body$, and, by convention, the
empty set is a subbody. The outward unit normal to $\bdry\mathcal{P}$
is $\v n$, and $\dA$ is the area element of $\bdry\mathcal{P}$.
The union of two disjoint subbodies is a subbody, but the union, the
intersection and the difference of two subbodies which are not disjoint
are, in general, not subbodies. In particular, the collection of subbodies
of $\body$ is not a field of sets.

\textbf{The field generated by the open sets.} Let $\mathcal{A}$
be the smallest field of subsets of $\body$ that contains the relatively
open subsets of $\body$. A subset $A\subset\body$ belongs to $\mathcal{A}$
if and only if it is a finite disjoint union of sets of the form $U\cap C$,
where $U$ is open and $C$ is closed in $\body$ \cite[Sect.~2]{SdB91}.
Indeed, the sets of the form $U\cap C$ contain $\empt$ and $\body$
and are closed under finite intersections, and the complement of $U\cap C$
in $\body$ is the disjoint union of the closed set $\body\setminus U$
and the open set $U\setminus C=U\cap(\body\setminus C)$. A collection
of sets with these properties is a semialgebra, and the field it generates
consists of the finite disjoint unions of its members \cite[p.~7]{BB83}.
The $\sigma$-field generated by $\mathcal{A}$ is the Borel $\sigma$-field
of $\body$. A sequence of sets $A_{i}$ converges to a set $A$,
$A_{i}\to A$, if
\begin{equation}
\chi_{A_{i}}(x)\tto\chi_{A}(x),\qquad\text{as }i\tto\infty,\qquad\text{for every }x\in\body,\label{eq:setlimit}
\end{equation}
where $\chi_{A}$ is the characteristic function of $A$. Equivalently,
$\liminf_{i}A_{i}=\limsup_{i}A_{i}=A$. We use the following facts,
proved in \cite[Props.~2.4 and 2.6 and Cor.~2.5]{SdB91} by constructions
of differential topology.
\begin{enumerate}
\item[(F1)] For every $A\in\mathcal{A}$, there is a sequence of subbodies of
$\body$ converging to $A$.
\item[(F2)] If $A_{1},\dots,A_{n}\in\mathcal{A}$ are disjoint, there are sequences
$\mathcal{P}_{1i}\to A_{1},\dots,\mathcal{P}_{ni}\to A_{n}$ of subbodies
of $\body$ such that $\mathcal{P}_{1i},\dots,\mathcal{P}_{ni}$ are
mutually disjoint for every $i$. Moreover, for every $\gd>0$, the
subbodies $\mathcal{P}_{ji}$ lie in the $\gd$-neighborhood of $A_{j}$
for all large $i$.
\end{enumerate}
\textbf{Measures.} The Lebesgue measure on $\rthree$ is $\mathcal{L}^{3}$,
and $V(A)=\mathcal{L}^{3}(A)$ is the volume of $A$. A Borel measure
is a countably additive real (or $\rthree$-valued) set function on
the Borel sets of $\body$. It is bounded, and $\abs{\mu}$ denotes
its total variation measure. The measure $\mu$ is absolutely continuous
with respect to $\mathcal{L}^{3}$, $\mu\ll\mathcal{L}^{3}$, if $\mu(A)=0$
whenever $V(A)=0$. By the Radon\textendash Nikodym theorem, this
holds if and only if there is a unique $g\in\lp 1(\body)$ such that
\begin{equation}
\mu(A)=\int_{A}g\dV\label{eq:RN}
\end{equation}
for every Borel set $A$. The function $g=\dee{\mu}/\dee{\mathcal{L}^{3}}$
is the Radon\textendash Nikodym derivative of $\mu$. We will use
the following approximation property \cite[Sect.~13, Thm.~D]{Hal50},
where $A\triangle A'=(A\setminus A')\cup(A'\setminus A)$ denotes
the symmetric difference.
\begin{lem}
\label{lem:approx}Let $\gl$ be a finite positive Borel measure on
$\body$. For every Borel set $A$ and every $\eps>0$, there is $A'\in\mathcal{A}$
such that $\gl(A\,\triangle\,A')<\eps$.
\end{lem}

\textbf{Velocity fields and multi-indices.} For a multi-index $\ga=(\ga_{1},\ga_{2},\ga_{3})$,
we write $\abs{\ga}=\ga_{1}+\ga_{2}+\ga_{3}$, $\ga!=\ga_{1}!\ga_{2}!\ga_{3}!$,
$x^{\ga}=x_{1}^{\ga_{1}}x_{2}^{\ga_{2}}x_{3}^{\ga_{3}}$, and $\bdry^{\ga}$
for the corresponding partial derivative. For $i=1,2,3$, we also
denote by $i$ the multi-index whose $i$th entry is $1$ and whose
other entries vanish, so that $\bdry^{i}=\bdry/\bdry x_{i}$ and $x^{i}=x_{i}$.
We write $\gb\les\ga$ if $\gb_{i}\les\ga_{i}$ for $i=1,2,3$, and
$\gb<\ga$ if, in addition, $\gb\neq\ga$. For $\gb\les\ga$, we denote
by $\ga-\gb$ the multi-index $(\ga_{1}-\gb_{1},\ga_{2}-\gb_{2},\ga_{3}-\gb_{3})$.
For a subbody $\mathcal{P}$ and an integer $r\ges0$, $C^{r}(\mathcal{P},\rthree)$
is the space of $C^{r}$ velocity fields $\v w$ on $\mathcal{P}$
with the norm
\begin{equation}
\norm{\v w}_{r,\mathcal{P}}=\max_{p=1,2,3,\ \abs{\ga}\les r}\ \sup_{x\in\mathcal{P}}\abs{\bdry^{\ga}w_{p}(x)}.\label{eq:Crnorm}
\end{equation}
Since $\mathcal{P}$ is a compact submanifold with smooth boundary,
every element of $C^{r}(\mathcal{P},\rthree)$ is the restriction
of an element of $C^{r}(\body,\rthree)$. We denote by $\{\v e_{p}\}$
the standard basis of $\rthree$ and use the summation convention
for the indices $p,q,i,j=1,2,3$.

\section{Set functions on subbodies}

\label{sec:setfunctions}

Let $\mu$ be a real valued or $\rthree$-valued set function defined
on the subbodies of $\body$, with $\mu(\empt)=0$. Examples are the
mass, the electric charge and the resultant force of the subbodies.
We consider the following conditions.
\begin{assumption}
\label{ass:setfunction}
\begin{enumerate}
\item[(S1)] \emph{Additivity.} If $\mathcal{P}_{1}$ and $\mathcal{P}_{2}$ are
disjoint subbodies of $\body$, then $\mu(\mathcal{P}_{1}\cup\mathcal{P}_{2})=\mu(\mathcal{P}_{1})+\mu(\mathcal{P}_{2})$.
\item[(S2)] \emph{Continuity.} If $A\in\mathcal{A}$ and $\mathcal{P}_{i}\to A$
is a sequence of subbodies of $\body$, then the sequence $\mu(\mathcal{P}_{i})$
converges, and its limit is independent of the sequence $\mathcal{P}_{i}$.
\item[(S3)] \emph{Boundedness.} There is $K$ such that $\abs{\mu(\mathcal{P})}\les K$
for every subbody $\mathcal{P}$ of $\body$.
\end{enumerate}
\end{assumption}

\begin{thm}
\label{thm:extension}A set function $\mu$ on the subbodies of $\body$
satisfies (S1)\textendash (S3) if and only if there is a Borel measure
$\nu$ on $\body$ such that $\nu(\mathcal{P})=\mu(\mathcal{P})$
for every subbody $\mathcal{P}$. The measure $\nu$ is unique, and
$\nu(A)=\lim_{i}\mu(\mathcal{P}_{i})$ for every $A\in\mathcal{A}$
and every sequence of subbodies $\mathcal{P}_{i}\to A$.
\end{thm}

\begin{proof}
We first show that the conditions are sufficient. This is \cite[Prop.~3.1]{SdB91},
and we only outline the argument. By (F1) and (S2), $\nu(A):=\lim_{i}\mu(\mathcal{P}_{i})$
is well defined on $\mathcal{A}$, and (F2) together with (S1) shows
that $\nu$ is finitely additive on $\mathcal{A}$. Using decreasing
sequences of approximating subbodies, it is shown that $\nu$ is continuous
from above at the empty set, hence countably additive on $\mathcal{A}$.
By (S3), $\nu$ is bounded, and it extends uniquely to the Borel $\sigma$-field,
the $\sigma$-field generated by $\mathcal{A}$.

We now show that the conditions are necessary. Let $\nu$ be a Borel
measure. Additivity on disjoint subbodies is clear, and $\abs{\nu(\mathcal{P})}\les\abs{\nu}(\body)$.
If $\mathcal{P}_{i}\to A$, then $\chi_{\mathcal{P}_{i}}\to\chi_{A}$
pointwise, and since $\abs{\chi_{\mathcal{P}_{i}}}\les1$ and $\abs{\nu}$
is finite, the dominated convergence theorem gives $\nu(\mathcal{P}_{i})=\int\chi_{\mathcal{P}_{i}}\dee{\nu}\to\int\chi_{A}\dee{\nu}=\nu(A)$.
Uniqueness holds because two measures that agree on subbodies agree
on $\mathcal{A}$ by this continuity, and hence on the Borel sets.
\end{proof}
We now add a bound by the volume.
\begin{assumption}
\label{ass:volume}
\begin{enumerate}
\item[(S4)] \emph{Volume bound.} There is $K$ such that $\abs{\mu(\mathcal{P})}\les K\,V(\mathcal{P})$
for every subbody $\mathcal{P}$ of $\body$.
\end{enumerate}
\end{assumption}

Clearly, (S4) implies (S3).
\begin{thm}
\label{thm:RN-set}Let $\mu$ satisfy (S1), (S2) and (S4), and let
$\nu$ be the measure of Theorem~\ref{thm:extension}. Then $\nu\ll\mathcal{L}^{3}$,
and its Radon\textendash Nikodym derivative $g=\dee{\nu}/\dee{\mathcal{L}^{3}}$
satisfies $\abs g\les K$ almost everywhere. Thus,
\begin{equation}
\mu(\mathcal{P})=\int_{\mathcal{P}}g\dV,\qquad g\in\linf(\body),\label{eq:RN-set}
\end{equation}
for every subbody $\mathcal{P}$. Conversely, every set function of
the form (\ref{eq:RN-set}) satisfies (S1), (S2) and (S4) with $K=\norm g_{\linf}$.
\end{thm}

\begin{proof}
We first show that
\begin{equation}
\abs{\nu(A)}\les K\,V(A)\label{eq:bound-borel}
\end{equation}
for every Borel set $A$. For $A\in\mathcal{A}$, let $\mathcal{P}_{i}\to A$.
Then $V(\mathcal{P}_{i})\to V(A)$ by dominated convergence, and (\ref{eq:bound-borel})
follows from (S4) by passing to the limit. For a Borel set $A$ and
$\eps>0$, Lemma~\ref{lem:approx} applied to $\gl=\abs{\nu}+\mathcal{L}^{3}$
gives $A'\in\mathcal{A}$ with $\gl(A\triangle A')<\eps$. Then
\[
\abs{\nu(A)}\les\abs{\nu(A')}+\abs{\nu}(A\triangle A')\les K\,V(A')+\eps\les K\,V(A)+(K+1)\eps,
\]
and (\ref{eq:bound-borel}) follows since $\eps$ is arbitrary. In
particular, $\nu(A)=0$ whenever $V(A)=0$, and the Radon\textendash Nikodym
theorem gives $g\in\lp 1(\body)$ with $\nu(A)=\int_{A}g\dV$.

\begin{detailsbox}

\subsection*{Details on the case $A\in\mathcal{A}$.}

The subbodies $\mathcal{P}_{i}$ converge to $A$ in the sense of
(\ref{eq:setlimit}), that is, $\chi_{\mathcal{P}_{i}}\to\chi_{A}$
at every point of $\body$. The functions $\chi_{\mathcal{P}_{i}}$
are bounded by the integrable function $\chi_{\body}$, and the dominated
convergence theorem gives
\[
V(\mathcal{P}_{i})=\int_{\body}\chi_{\mathcal{P}_{i}}\dV\tto\int_{\body}\chi_{A}\dV=V(A).
\]
By Theorem~\ref{thm:extension}, $\nu(A)=\lim_{i}\mu(\mathcal{P}_{i})$.
Applying (S4) to each subbody $\mathcal{P}_{i}$ and passing to the
limit on both sides of $\abs{\mu(\mathcal{P}_{i})}\les K\,V(\mathcal{P}_{i})$
gives $\abs{\nu(A)}\les K\,V(A)$.

\end{detailsbox}

\begin{detailsbox}

\subsection*{Details on the case of a Borel set.}

The measure $\gl=\abs{\nu}+\mathcal{L}^{3}$ is chosen so that a single
set $A'$ controls two error terms. Since both terms of $\gl$ are
nonnegative, $\gl(A\triangle A')<\eps$ implies
\[
\abs{\nu}(A\triangle A')<\eps,\qquad V(A\triangle A')<\eps.
\]
For the first inequality of the chain, we decompose $A$ and $A'$
into disjoint parts, $A=(A\cap A')\cup(A\setminus A')$ and $A'=(A\cap A')\cup(A'\setminus A)$.
The additivity of $\nu$ gives
\[
\nu(A)=\nu(A')+\nu(A\setminus A')-\nu(A'\setminus A).
\]
We have $\abs{\nu(E)}\les\abs{\nu}(E)$ for every Borel set $E$,
and the sets $A\setminus A'$ and $A'\setminus A$ are disjoint with
union $A\triangle A'$. Hence,
\[
\abs{\nu(A)}\les\abs{\nu(A')}+\abs{\nu}(A\setminus A')+\abs{\nu}(A'\setminus A)=\abs{\nu(A')}+\abs{\nu}(A\triangle A').
\]
The second inequality of the chain uses $\abs{\nu(A')}\les K\,V(A')$,
which holds by the first part of the proof because $A'\in\mathcal{A}$,
and $\abs{\nu}(A\triangle A')<\eps$. For the third inequality, the
inclusion $A'\subset A\cup(A'\setminus A)$ gives
\[
V(A')\les V(A)+V(A'\setminus A)\les V(A)+V(A\triangle A')<V(A)+\eps,
\]
and multiplying by $K$ yields $K\,V(A')\les K\,V(A)+K\eps$. Altogether,
\[
\abs{\nu(A)}\les K\,V(A)+(K+1)\eps\qquad\text{for every }\eps>0.
\]
The left-hand side does not depend on $\eps$, and letting $\eps\to0$
gives (\ref{eq:bound-borel}).

\end{detailsbox}

\begin{detailsbox}

\subsection*{Details on the Radon\textendash Nikodym step.}

If $V(A)=0$, then (\ref{eq:bound-borel}) gives $\abs{\nu(A)}\les0$,
that is, $\nu(A)=0$. This is the absolute continuity $\nu\ll\mathcal{L}^{3}$.
The measure $\nu$ is finite and $\mathcal{L}^{3}$ is finite on the
bounded set $\body$. The Radon\textendash Nikodym theorem, applied
to each component of $\nu$ in the vector valued case, provides the
density $g\in\lp 1(\body)$ in the representation (\ref{eq:RN}).

\end{detailsbox}

We now show that $\abs g\les K$ almost everywhere. Let $\v e$ be
a unit vector (or $\v e=\pm1$ in the real case), $\gd>0$, and $A=\{x\mid\v e\cdot g(x)>K+\gd\}$.
By (\ref{eq:bound-borel}),
\[
(K+\gd)\,V(A)\les\int_{A}\v e\cdot g\dV=\v e\cdot\nu(A)\les K\,V(A),
\]
so that $V(A)=0$. Taking $\v e$ in a countable dense subset of the
unit sphere and $\gd=1/k$, $k=1,2,\dots$, we obtain $\abs g\les K$
almost everywhere. Finally, the converse follows from the converse
part of Theorem~\ref{thm:extension}.
\end{proof}
\begin{detailsbox}

\subsection*{Details on the bound on $g$.}

The set $A=\{x\mid\v e\cdot g(x)>K+\gd\}$ is a Borel set, since $g$
is measurable. On $A$, the integrand $\v e\cdot g$ exceeds $K+\gd$,
which gives the first inequality of the display. The equality is the
representation $\nu(A)=\int_{A}g\dV$ contracted with the constant
vector $\v e$, and the last inequality follows from (\ref{eq:bound-borel})
and $\abs{\v e\cdot\nu(A)}\les\abs{\nu(A)}$. The display gives $\gd\,V(A)\les0$,
hence $V(A)=0$. Thus, for each unit vector $\v e$ and each $\gd>0$,
the inequality $\v e\cdot g\les K+\gd$ holds outside a set of volume
zero. Let $\{\v e_{n}\}$ be a countable dense subset of the unit
sphere. Since a countable union of sets of volume zero has volume
zero, there is a set $Z$ with $V(Z)=0$ such that
\[
\v e_{n}\cdot g(x)\les K+\frac{1}{k}\qquad\text{for all }n,\ k\text{ and all }x\notin Z.
\]
For $x\notin Z$, letting $k\to\infty$ and using the density of $\{\v e_{n}\}$,
\[
\abs{g(x)}=\sup_{\abs{\v e}=1}\v e\cdot g(x)=\sup_{n}\v e_{n}\cdot g(x)\les K.
\]

\end{detailsbox}

\begin{detailsbox}

\subsection*{Details on the converse.}

Let $\mu(\mathcal{P})=\int_{\mathcal{P}}g\dV$ with $g\in\linf(\body)$.
Then $\mu$ is the restriction to subbodies of the Borel measure $A\mapsto\int_{A}g\dV$,
and the converse part of Theorem~\ref{thm:extension} gives (S1)
and (S2). Condition (S4) follows from
\[
\abs{\mu(\mathcal{P})}\les\int_{\mathcal{P}}\abs g\dV\les\norm g_{\linf}V(\mathcal{P}).
\]

\end{detailsbox}
\begin{rem}
\label{rem:resultant}In the classical setting (\ref{eq:classical}),
the resultant force $\v F(\mathcal{P})$ is an $\rthree$-valued set
function. If it is additive, continuous and bounded by the volume,
Theorem~\ref{thm:RN-set} represents it as
\begin{equation}
\v F(\mathcal{P})=\int_{\mathcal{P}}\v r\dV,\qquad\v r\in\linf(\body,\rthree),\label{eq:selfforce}
\end{equation}
 and we call $\v r$ the self-force density. It is the resultant force
per unit volume, the part of the force system that is not balanced,
and it vanishes if and only if the forces are balanced on every subbody.

To interpret (\ref{eq:selfforce}) in terms of a stress, assume that
the traction is given by a continuously differentiable stress field
$\gs$, that is, $\v t_{\mathcal{P}}=\gs\v n$. By the divergence
theorem, the net surface force on a subbody is
\[
\int_{\bdry\mathcal{P}}\gs\v n\dA=\int_{\mathcal{P}}\diver\gs\dV,
\]
 and (\ref{eq:classical}) gives $\v F(\mathcal{P})=\int_{\mathcal{P}}(\v b+\diver\gs)\dV$.
Comparing with (\ref{eq:selfforce}) for all subbodies, and using
the uniqueness in Theorem~\ref{thm:extension}, we obtain
\[
\v r=\v b+\diver\gs,\qquad\text{equivalently,}\qquad\v b=\v r-\diver\gs,
\]
 almost everywhere. For balanced forces, $\v r=0$, and this is the
classical equation $\v b=-\diver\gs$. Without balance, the self-force
density is the part of the body force that is not compensated by the
divergence of the stress. If $\v b$ is also bounded, the volume bound
on the resultant force is equivalent to a volume bound on the net
surface force. Theorem~\ref{thm:classical} shows that, under the
Cauchy postulate with a continuous traction, this bound alone implies
the existence of a continuous stress $\gs$, and that $\diver\gs$
is the Radon\textendash Nikodym derivative of the net surface force.

The resultant forces alone do not determine the stress. To determine
it, one needs the virtual power of the forces for nonconstant velocity
fields, which is the subject of the next section, or the tractions,
which is the subject of Section~\ref{sec:classical}. That balance
laws alone do not characterize equilibrium for continua of order $r\ge2$
is shown in \cite{RdI26}.
\end{rem}

\section{Force systems and hyperstress measures}

\label{sec:forcesystems}

Let $r\ges0$ be an integer, the order of the continuum theory.
\begin{defn}
\label{def:forcesystem}A force system of order $r$ on the body $\body$
is a collection $\{F_{\mathcal{P}}\}$, indexed by the subbodies $\mathcal{P}$
of $\body$, where each $F_{\mathcal{P}}$ is a continuous linear
functional on $C^{r}(\mathcal{P},\rthree)$, and $F_{\empt}=0$.
\end{defn}

We interpret $F_{\mathcal{P}}(\v w)$ as the virtual power of the
forces acting on $\mathcal{P}$ for the virtual velocity field $\v w$.
In the following, $\v w$ is a field in $C^{r}(\body,\rthree)$, and
we write $F_{\mathcal{P}}(\v w)$ for $F_{\mathcal{P}}(\v w\resto{\mathcal{P}})$.
\begin{defn}
\label{def:consistent}A force system of order $r$ is consistent
if it satisfies the following conditions.
\begin{enumerate}
\item[(C1)] \emph{Additivity.} If $\mathcal{P}_{1}$ and $\mathcal{P}_{2}$ are
disjoint subbodies, then $F_{\mathcal{P}_{1}\cup\mathcal{P}_{2}}(\v w)=F_{\mathcal{P}_{1}}(\v w)+F_{\mathcal{P}_{2}}(\v w)$
for every $\v w\in C^{r}(\body,\rthree)$.
\item[(C2)] \emph{Continuity.} If $A\in\mathcal{A}$ and $\mathcal{P}_{i}\to A$,
then, for every $\v w\in C^{r}(\body,\rthree)$, the sequence $F_{\mathcal{P}_{i}}(\v w)$
converges, and its limit is independent of the sequence $\mathcal{P}_{i}$.
\item[(C3)] \emph{Boundedness.} There is $K$ such that $\abs{F_{\mathcal{P}}(\v w)}\les K\norm{\v w}_{r,\mathcal{P}}$
for every subbody $\mathcal{P}$ and every $\v w\in C^{r}(\body,\rthree)$.
\end{enumerate}
\end{defn}

For a fixed $\v w$, the set function $\mathcal{P}\mapsto F_{\mathcal{P}}(\v w)$
satisfies (S1)\textendash (S3). The boundedness condition is uniform
in the subbody, which is stronger than the continuity of each $F_{\mathcal{P}}$
separately.
\begin{thm}[{{\cite[Prop.~4.5]{SdB91}}}]
\label{thm:stressmeasures}A force system of order $r$ on $\body$
is consistent if and only if there are Borel measures $\gs_{p\ga}$
on $\body$, $p=1,2,3$, $\abs{\ga}\les r$, such that
\begin{equation}
F_{\mathcal{P}}(\v w)=\sum_{\abs{\ga}\les r}\int_{\mathcal{P}}\bdry^{\ga}w_{p}\,\dee{\gs_{p\ga}}\label{eq:stressmeasures}
\end{equation}
for every subbody $\mathcal{P}$ and every $\v w$. The measures $\gs_{p\ga}$,
the hyperstress measures, are uniquely determined by the force system.
\end{thm}

For $r=1$, we also call the hyperstress measures stress measures,
and we distinguish their components of order zero in Remark~\ref{rem:order1}.
We outline the proof of the theorem, since the construction is used
below.

We first show that the representation is unique. Let $\{\gs_{q\ga}\}$
and $\{\gs'_{q\ga}\}$ both represent the force system by (\ref{eq:stressmeasures}),
and let $\tau_{q\ga}=\gs_{q\ga}-\gs'_{q\ga}$. Subtracting the two
representations gives
\[
\sum_{\abs{\ga}\les r}\int_{\mathcal{P}}\bdry^{\ga}w_{q}\,\dee{\tau_{q\ga}}=0
\]
for every subbody $\mathcal{P}$ and every field $\v w$. For $q=1,2,3$
and $\abs{\ga}\les r$, let
\begin{equation}
\v w_{q\ga}(x)=\frac{x^{\ga}}{\ga!}\,\v e_{q}.\label{eq:monomials}
\end{equation}
 Since $\bdry^{\gb}(x^{\ga}/\ga!)=x^{\ga-\gb}/(\ga-\gb)!$ for $\gb\les\ga$
and vanishes otherwise, we obtain
\[
\tau_{q\ga}(\mathcal{P})=-\sum_{\gb<\ga}\int_{\mathcal{P}}\frac{x^{\ga-\gb}}{(\ga-\gb)!}\,\dee{\tau_{q\gb}}.
\]
For $\abs{\ga}=0$, the sum is empty, and $\tau_{q0}$ vanishes on
every subbody. By Theorem~\ref{thm:extension}, a measure is determined
by its values on subbodies, and $\tau_{q0}=0$. If $\tau_{q\gb}=0$
for $\abs{\gb}<\abs{\ga}$, the right-hand side vanishes, and the
same argument gives $\tau_{q\ga}=0$. Induction on $\abs{\ga}$ gives
$\gs_{q\ga}=\gs'_{q\ga}$ for all $q$ and $\ga$.

\begin{detailsbox}

\subsection*{Details on the recursion (\ref{eq:recursion})}

For a monomial, the derivative factors over the coordinates. For $\gb_{i}\les\ga_{i}$,
\[
\frac{\bdry^{\gb_{i}}}{\bdry x_{i}^{\gb_{i}}}\Big(\frac{x_{i}^{\ga_{i}}}{\ga_{i}!}\Big)=\frac{x_{i}^{\ga_{i}-\gb_{i}}}{(\ga_{i}-\gb_{i})!},
\]
and the derivative vanishes for $\gb_{i}>\ga_{i}$. Taking the product
over $i=1,2,3$ gives $\bdry^{\gb}(x^{\ga}/\ga!)=x^{\ga-\gb}/(\ga-\gb)!$
for $\gb\les\ga$, and $\bdry^{\gb}(x^{\ga}/\ga!)=0$ otherwise. The
field $\v w_{q\ga}$ has the single nonzero component $(\v w_{q\ga})_{q}=x^{\ga}/\ga!$.
Substituting it in (\ref{eq:stressmeasures}), only the terms with
$p=q$ and $\gb\les\ga$ remain, and
\[
F_{\mathcal{P}}(\v w_{q\ga})=\sum_{\gb\les\ga}\int_{\mathcal{P}}\frac{x^{\ga-\gb}}{(\ga-\gb)!}\,\dee{\gs_{q\gb}}.
\]
The term $\gb=\ga$ is $\gs_{q\ga}(\mathcal{P})$, since $x^{0}/0!=1$,
and the remaining terms are those of (\ref{eq:recursion}). The same
computation, with $\tau_{q\gb}$ in place of $\gs_{q\gb}$, gives
the relation used in the proof of uniqueness.

\end{detailsbox}

We now show existence. Given a consistent force system, we define
the measures $\gs_{q\ga}$ recursively by
\begin{equation}
F_{\mathcal{P}}(\v w_{q\ga})=\gs_{q\ga}(\mathcal{P})+\sum_{\gb<\ga}\int_{\mathcal{P}}\frac{x^{\ga-\gb}}{(\ga-\gb)!}\,\dee{\gs_{q\gb}},\label{eq:recursion}
\end{equation}
using Theorem~\ref{thm:extension} at each order. For $\abs{\ga}=0$,
the sum is empty, and $\gs_{q0}$ is the measure that extends the
set function $\mathcal{P}\mapsto F_{\mathcal{P}}(\v e_{q})$. For
$\abs{\ga}>0$, $\gs_{q\ga}$ is the measure that extends the set
function $\mathcal{P}\mapsto F_{\mathcal{P}}(\v w_{q\ga})$ minus
the integrals of the measures already constructed. Conversely, the
computation in the proof of uniqueness, with $\gs_{q\gb}$ in place
of $\tau_{q\gb}$, shows that hyperstress measures that represent
the force system satisfy (\ref{eq:recursion}). With the measures
defined in this way, the two sides of (\ref{eq:stressmeasures}) agree
on polynomial fields of degree at most $r$, hence, by (C1), on piecewise
polynomial fields over unions of disjoint subbodies. The main technical
step of \cite{SdB91} is that a field in $C^{r}(\body,\rthree)$ is
approximated in this way, using subbodies that converge to $\body$
and (C2), (C3).\footnote{In the proof of \cite[Prop.~4.2]{SdB91}, which gives this approximation,
the sets $A_{\gl\gb}$ should be defined using the coordinates $x_{p}$
in place of the powers $x_{p}^{\ga_{p}}$, and step (iii) of the estimate
has to be modified accordingly. The approximation is carried out in the details below, using the
localization in (F2).}

\begin{detailsbox}

\subsection*{Details on the construction of the hyperstress measures}

The measures are constructed by induction on $\abs{\ga}$. Note that
$\gb<\ga$ implies $\abs{\gb}<\abs{\ga}$. For a fixed field $\v w$,
the set function $\mathcal{P}\mapsto F_{\mathcal{P}}(\v w)$ satisfies
(S1) and (S2) by (C1) and (C2), and it satisfies (S3) with the constant
$K\norm{\v w}_{r,\body}$ by (C3). For $\abs{\ga}=0$, the field $\v w_{q0}$
is the constant field $\v e_{q}$, and (\ref{eq:recursion}) reads
$F_{\mathcal{P}}(\v e_{q})=\gs_{q0}(\mathcal{P})$. Theorem~\ref{thm:extension}
gives a unique Borel measure $\gs_{q0}$ with this property.

Assume that the bounded Borel measures $\gs_{q\gb}$ have been constructed
for $\abs{\gb}<\abs{\ga}$. For each $\gb<\ga$, the function $x^{\ga-\gb}/(\ga-\gb)!$
is continuous and bounded on $\body$, and the set function $\mathcal{P}\mapsto\int_{\mathcal{P}}x^{\ga-\gb}/(\ga-\gb)!\,\dee{\gs_{q\gb}}$
is the restriction to subbodies of a bounded Borel measure. By the
converse part of Theorem~\ref{thm:extension}, it satisfies (S1)\textendash (S3).
The set function
\[
\mathcal{P}\longmapsto F_{\mathcal{P}}(\v w_{q\ga})-\sum_{\gb<\ga}\int_{\mathcal{P}}\frac{x^{\ga-\gb}}{(\ga-\gb)!}\,\dee{\gs_{q\gb}}
\]
is a finite linear combination of set functions that satisfy (S1)\textendash (S3),
and it satisfies these conditions as well. Theorem~\ref{thm:extension}
gives a unique Borel measure $\gs_{q\ga}$ that coincides with it
on subbodies, and (\ref{eq:recursion}) holds by construction.

By (\ref{eq:recursion}) and the computation above, the two sides
of (\ref{eq:stressmeasures}) agree for each field $\v w_{q\ga}$.
Both sides are linear in $\v w$, and every polynomial field of degree
at most $r$ is a linear combination of the fields $\v w_{q\ga}$.
Hence, the two sides agree on polynomial fields. Let $\mathcal{P}$
be the union of disjoint subbodies $\mathcal{P}_{1},\dots,\mathcal{P}_{k}$,
and let $\v w\in C^{r}(\body,\rthree)$ coincide on each $\mathcal{P}_{j}$
with a polynomial field of degree at most $r$. By (C1) and the additivity
of the integrals, each side of (\ref{eq:stressmeasures}) for $\mathcal{P}$
is the sum of the corresponding terms for the subbodies $\mathcal{P}_{j}$.
These agree, and the two sides agree for $\mathcal{P}$.

\end{detailsbox}

\begin{detailsbox}

\subsection*{Details on the approximation step}

We now show that the measures constructed above represent the force
system for every $\v w\in C^{r}(\body,\rthree)$, and not only for
piecewise polynomial fields. This is the approximation step of \cite{SdB91}.
Given $\v w$ and $\eps>0$, the body is divided into finitely many
disjoint sets of $\mathcal{A}$. On each of them, every derivative
$\bdry^{\ga}w_{p}$, $\abs{\ga}\les r$, varies in an interval of
length $\eps$, and every coordinate $x_{i}$ varies in an interval
of length $\eps/(\norm{\v w}_{r,\body}+1)$. On each set, $\v w$
is approximated in the $C^{r}$ norm, up to a constant multiple of
$\eps$, by a polynomial field of degree at most $r$. By (F2), there
are disjoint subbodies approximating these sets, and their union $\mathcal{P}_{i}$
converges to $\body$. Let $\v s_{i}$ be the resulting piecewise
polynomial field, so that $\norm{\v w-\v s_{i}}_{r,\mathcal{P}_{i}}\les c\,\eps$
for large $i$, with $c$ depending only on $r$. Denote by $G_{\mathcal{P}}(\v w)$
the right-hand side of (\ref{eq:stressmeasures}). Then
\[
\abs{F_{\mathcal{P}_{i}}(\v w)-F_{\mathcal{P}_{i}}(\v s_{i})}\les Kc\,\eps,\qquad\abs{G_{\mathcal{P}_{i}}(\v w)-G_{\mathcal{P}_{i}}(\v s_{i})}\les\Big(\sum_{p,\ga}\abs{\gs_{p\ga}}(\body)\Big)c\,\eps,
\]
by (C3) and by the boundedness of the measures. The two sides agree
on $\v s_{i}$. As $i\to\infty$, (C2) gives $F_{\mathcal{P}_{i}}(\v w)\to F_{\body}(\v w)$,
and the dominated convergence theorem gives $G_{\mathcal{P}_{i}}(\v w)\to G_{\body}(\v w)$.
Hence, $\abs{F_{\body}(\v w)-G_{\body}(\v w)}$ is bounded by a constant
times $\eps$, and it vanishes. The same argument applies to every
subbody in place of $\body$.

\end{detailsbox}

Finally, we show that, conversely, every collection of Borel measures
$\gs_{p\ga}$ on $\body$ defines a consistent force system by (\ref{eq:stressmeasures}).
For a subbody $\mathcal{P}$, the right-hand side of (\ref{eq:stressmeasures})
depends only on the restriction of $\v w$ to $\mathcal{P}$, and
it is linear in $\v w$. Since $\abs{\bdry^{\ga}w_{p}}\les\norm{\v w}_{r,\mathcal{P}}$
on $\mathcal{P}$,
\begin{equation}
\abs{F_{\mathcal{P}}(\v w)}\les\sum_{p,\ga}\abs{\gs_{p\ga}}(\mathcal{P})\,\norm{\v w}_{r,\mathcal{P}}\les K\norm{\v w}_{r,\mathcal{P}},\qquad K=\sum_{p,\ga}\abs{\gs_{p\ga}}(\body).\label{eq:converse-bound}
\end{equation}
 Hence, each $F_{\mathcal{P}}$ is a continuous linear functional
on $C^{r}(\mathcal{P},\rthree)$, and (C3) holds. Condition (C1) follows
from the additivity of the integrals over disjoint sets. If $A\in\mathcal{A}$
and $\mathcal{P}_{i}\to A$, then $\chi_{\mathcal{P}_{i}}\bdry^{\ga}w_{p}\to\chi_{A}\bdry^{\ga}w_{p}$
pointwise, with the bound $\norm{\v w}_{r,\body}$, and the dominated
convergence theorem gives
\[
F_{\mathcal{P}_{i}}(\v w)\tto\sum_{\abs{\ga}\les r}\int_{A}\bdry^{\ga}w_{p}\,\dee{\gs_{p\ga}},
\]
 which is independent of the sequence. This is (C2). This direction
of the theorem is used in the proof of Theorem~\ref{thm:classical}.
\begin{rem}
\label{rem:nonunique}A single continuous linear functional on $C^{r}(\body,\rthree)$
is also represented in the form (\ref{eq:stressmeasures}), by the
Hahn\textendash Banach and Riesz theorems, but the measures are not
unique, since the derivatives $\bdry^{\ga}w_{p}$ of a field are not
independent functions. They satisfy compatibility conditions, such
as the symmetry of the mixed derivatives and the relations between
a function and its derivatives. The uniqueness in Theorem~\ref{thm:stressmeasures}
is due to the knowledge of the forces on all subbodies, which breaks
these conditions. On disjoint subbodies, one may use different polynomial
fields, and the Taylor polynomial of degree $r$ about a point may
have arbitrary prescribed derivatives of orders up to $r$ at that
point. Hence, the derivatives of piecewise polynomial fields approximate
an arbitrary collection of continuous functions $g_{p\ga}$ uniformly
on subbodies that converge to $\body$, and the forces determine the
integrals
\begin{equation}
\sum_{\abs{\ga}\les r}\int_{\body}g_{p\ga}\,\dee{\gs_{p\ga}},\qquad g_{p\ga}\in C(\body).\label{eq:broken}
\end{equation}
 By the Riesz representation theorem, these integrals determine the
measures. The existence part of Theorem~\ref{thm:stressmeasures}
may be viewed in the same way. The force system defines a bounded
linear functional on the derivatives of piecewise polynomial fields,
which extends to arbitrary continuous functions $g_{p\ga}$, and the
hyperstress measures represent this extension. On the other hand,
every collection of measures that represents a single force on $\body$
defines, by restriction to subbodies, a consistent force system, and
different collections define different force systems. Hence, the force
on $\body$ does not determine the forces on its subbodies. This is
the static indeterminacy of continuum mechanics \cite{Seg86,Seg23}.

The representation of the power on a single subbody by tensor-valued
measures, which follows from a theorem of Schwartz, is the point of
departure of \cite{dISM12,RdI26}. In \cite{dIS11} it is observed
that the theorem of Schwartz does not consider families of functionals
associated with the subsets of a given set. Theorem~\ref{thm:stressmeasures}
concerns precisely such a family. Families of this type are also considered
in \cite{DMM06}, where a power of order $k$ that is countably additive
on subbodies and bounded by integrals of the derivatives of the velocity
with respect to measures, whose existence is assumed, is represented
by densities with respect to these measures. Here, only the bound
(C3) is assumed, and the measures are constructed. An analogous construction
for diffused subbodies, represented by continuous functions with values
in $[0,1]$, is given in \cite{DMM08}.
\end{rem}

\begin{detailsbox}

\subsection*{Details on the representation of a single force.}

We describe the representation of a force on the single body $\body$
and its lack of uniqueness, following \cite{Seg86} and \cite[Part III, pp.~247\textendash 251, and Sect.~21.1]{Seg23}.
Let $N$ be the number of pairs $(p,\ga)$, $p=1,2,3$, $|\ga|\les r$,
and let $\norm g=\max_{p,\ga}\sup_{\body}|g_{p\ga}|$ for $g=(g_{p\ga})\in C(\body)^{N}$.
The jet mapping, which assigns to a field $\v w\in C^{r}(\body,\rthree)$
the collection $j(\v w)=(\partial^{\ga}w_{p})$, is linear, and by
(\ref{eq:Crnorm}) $\norm{j(\v w)}=\norm{\v w}_{r,\body}$. Hence,
it is an isometry of $C^{r}(\body,\rthree)$ onto a subspace of $C(\body)^{N}$.

\emph{Representation.} Let $F$ be a continuous linear functional
on $C^{r}(\body,\rthree)$. The functional $j(\v w)\mapsto F(\v w)$
on the image of the jet mapping is linear and bounded, with the norm
$\norm F$. By the Hahn\textendash Banach theorem, it extends to a
linear functional on $C(\body)^{N}$ with the same norm. By the Riesz
representation theorem, the extension is given by Borel measures $\gs_{p\ga}$,
and
\[
F(\v w)=\sum_{|\ga|\les r}\int_{\body}\partial^{\ga}w_{p}\,d\gs_{p\ga}
\]
for every $\v w\in C^{r}(\body,\rthree)$.

\emph{The norm.} For every collection of measures that represents
$F$, we have $|F(\v w)|\les\sum_{p,\ga}|\gs_{p\ga}|(\body)\,\norm{\v w}_{r,\body}$.
The norm of the functional on $C(\body)^{N}$ given by a collection
of measures is the sum of their total variations, and equality holds
for the extension provided by the Hahn\textendash Banach theorem.
Therefore,
\[
\norm F=\min\sum_{p,\ga}|\gs_{p\ga}|(\body),
\]
where the minimum is taken over all the collections of measures that
represent $F$. The minimizing collections are the optimal hyperstresses
for the force $F$ \cite[Chap.~24]{Seg23}.

\emph{Non-uniqueness.} For $r=0$, the jet mapping is the identity,
and the measures are unique. For $r\ges1$, they are not. Let $\gs$
be a smooth tensor field that does not vanish identically and has
compact support in the interior of $\body$. For every $\v w\in C^{1}(\body,\rthree)$,
\[
\int_{\body}\big((\diver\gs)\cdot\v w+\gs_{pi}w_{p,i}\big)\dV=\int_{\body}(\gs_{pi}w_{p})_{,i}\dV=0.
\]
Hence, the measures $(\diver\gs)\dV$ and $\gs\dV$, with vanishing
measures of higher orders, represent the zero force on $\body$.

\emph{The relation to force systems.} Every collection of measures
that represents $F$ defines by (\ref{eq:stressmeasures}) a consistent
force system such that $F_{\body}=F$. In the example, $F_{\body}=0$,
while the forces on the subbodies are
\[
F_{\mathcal{P}}(\v w)=\int_{\mathcal{P}}\big((\diver\gs)\cdot\v w+\gs_{pi}w_{p,i}\big)\dV=\int_{\bdry\mathcal{P}}(\gs\v n)\cdot\v w\dA.
\]
By the uniqueness in Theorem~\ref{thm:stressmeasures}, they do not
all vanish, since the measures do not. Thus, a force on $\body$ does
not determine the forces on the subbodies, and a consistent force
system supplies exactly the information that is missing \cite[Sect.~21.5]{Seg23}.

\end{detailsbox}

\begin{detailsbox}

\subsection*{Details on breaking the compatibility}

We write $N$ for the number of pairs $(p,\ga)$, $p=1,2,3$, $\abs{\ga}\les r$,
and $\norm g=\max_{p,\ga}\sup_{\body}\abs{g_{p\ga}}$ for $g=(g_{p\ga})\in C(\body)^{N}$.

\emph{Lemma.} Let $g\in C(\body)^{N}$ and $\eps>0$. There are disjoint
sets $A_{1},\dots,A_{n}\in\mathcal{A}$ with union $\body$, polynomial
fields $\v s^{1},\dots,\v s^{n}$ of degree at most $r$ and disjoint
subbodies $\mathcal{P}_{1k}\to A_{1},\dots,\mathcal{P}_{nk}\to A_{n}$
such that, for all large $k$ and for all $j$, $p$ and $\ga$,
\begin{equation}
\abs{\bdry^{\ga}s_{p}^{j}(x)-g_{p\ga}(x)}\les\eps\qquad\text{for }x\in\mathcal{P}_{jk}.\label{eq:jetapprox}
\end{equation}

We now show the lemma. Let $\go$ be a common modulus of continuity
of the functions $g_{p\ga}$ on the compact set $\body$, and let
$0<\gd\les1/2$. The intersections of $\body$ with the half-open
cubes $(\gd/2)\,(a+[0,1)^{3})$, $a\in\mathbb{Z}^{3}$, are finitely
many disjoint sets $A_{j}$ of diameter less than $\gd$ with union
$\body$. Each of them is the intersection of a relatively open and
a relatively closed subset of $\body$, and it belongs to $\mathcal{A}$.
By (F2), there are disjoint subbodies $\mathcal{P}_{jk}\to A_{j}$
which, for large $k$, lie in the $\gd$-neighborhoods of the sets
$A_{j}$. Choose $x_{j}\in A_{j}$ and let $\v s^{j}$ be the Taylor
polynomial field with the prescribed derivatives at $x_{j}$,
\[
s_{p}^{j}(x)=\sum_{\abs{\gb}\les r}g_{p\gb}(x_{j})\,\frac{(x-x_{j})^{\gb}}{\gb!}.
\]
 Then $\bdry^{\ga}s_{p}^{j}(x)$ is the sum of the terms $g_{p\gb}(x_{j})(x-x_{j})^{\gb-\ga}/(\gb-\ga)!$
over $\gb\ges\ga$, $\abs{\gb}\les r$, and the term with $\gb=\ga$
is $g_{p\ga}(x_{j})$. A point $x\in\mathcal{P}_{jk}$ is at distance
less than $\gd$ from a point of $A_{j}$, so that $\abs{x-x_{j}}<2\gd\les1$.
With $c$ the number of multi-indices of order at most $r$, we obtain
\begin{multline*}
\abs{\bdry^{\ga}s_{p}^{j}(x)-g_{p\ga}(x)}\les\abs{g_{p\ga}(x_{j})-g_{p\ga}(x)}+\sum_{\gb>\ga}\abs{g_{p\gb}(x_{j})}\,(2\gd)^{\abs{\gb-\ga}}\\
\les\go(2\gd)+2c\norm g\gd.
\end{multline*}
 Choosing $\gd$ such that the right-hand side is at most $\eps$
gives (\ref{eq:jetapprox}).

The subbodies $\mathcal{P}_{1k},\dots,\mathcal{P}_{nk}$ are disjoint
and compact. Hence, there are smooth functions $\psi_{1},\dots,\psi_{n}$
with disjoint supports such that $\psi_{j}=1$ on a neighborhood of
$\mathcal{P}_{jk}$, and the field $\v s_{k}=\sum_{j}\psi_{j}\v s^{j}$
belongs to $C^{r}(\body,\rthree)$ and coincides with $\v s^{j}$
near $\mathcal{P}_{jk}$. The union $\mathcal{P}_{k}=\bigcup_{j}\mathcal{P}_{jk}$
is a subbody, and $\chi_{\mathcal{P}_{k}}=\sum_{j}\chi_{\mathcal{P}_{jk}}\to\sum_{j}\chi_{A_{j}}=1$,
that is, $\mathcal{P}_{k}\to\body$.

\emph{Uniqueness.} We now show that the integrals (\ref{eq:broken})
determine the measures, and that they are determined by the force
system. Let $\{\gs_{p\ga}\}$ and $\{\gs'_{p\ga}\}$ both represent
the force system, let $\tau_{p\ga}=\gs_{p\ga}-\gs'_{p\ga}$, and let
$\gl=\sum_{p,\ga}\abs{\tau_{p\ga}}$. For $g$ and $\eps$ as in the
lemma, (\ref{eq:stressmeasures}) gives
\[
\sum_{p,\ga}\int_{\mathcal{P}_{k}}\bdry^{\ga}(\v s_{k})_{p}\,\dee{\tau_{p\ga}}=F_{\mathcal{P}_{k}}(\v s_{k})-F_{\mathcal{P}_{k}}(\v s_{k})=0,
\]
 and by (\ref{eq:jetapprox}), for large $k$,
\[
\Big|\sum_{p,\ga}\int_{\mathcal{P}_{k}}g_{p\ga}\,\dee{\tau_{p\ga}}\Big|\les\eps\,\gl(\body).
\]
 As $k\to\infty$, $\chi_{\mathcal{P}_{k}}g_{p\ga}\to g_{p\ga}$ pointwise
with the bound $\norm g$, and the dominated convergence theorem gives
$\abs{\sum_{p,\ga}\int_{\body}g_{p\ga}\,\dee{\tau_{p\ga}}}\les\eps\,\gl(\body)$.
Since $\eps$ is arbitrary, the integral vanishes for every $g\in C(\body)^{N}$.
Taking $g$ with a single nonzero component $g_{p\ga}$, the uniqueness
in the Riesz representation theorem gives $\tau_{p\ga}=0$.

\emph{Existence.} We now prove the existence part of Theorem~\ref{thm:stressmeasures}
in this way, without the recursion (\ref{eq:recursion}). Throughout,
$K$ is the constant of (C3), and, for $A\subset\body$ and $\gd>0$,
$\mathcal{U}_{\gd}(A)$ denotes the set of points of $\body$ at distance
less than $\gd$ from $A$. For $g\in C(\body)^{N}$, we write $\abs{g(x)}=\max_{p,\ga}\abs{g_{p\ga}(x)}$.
For a field $\v v\in C^{r}(\body,\rthree)$, let $\nu^{\v v}$ be
the measure that extends $\mathcal{P}\mapsto F_{\mathcal{P}}(\v v)$
by Theorem~\ref{thm:extension}. Since each $F_{\mathcal{P}}$ is
linear, the uniqueness in Theorem~\ref{thm:extension} gives $\nu^{a\v v+b\v u}=a\nu^{\v v}+b\nu^{\v u}$.

\emph{Step 1. A bound for sums over disjoint sets.} Let $A_{1},\dots,A_{n}\in\mathcal{A}$
be disjoint, let $\v v^{1},\dots,\v v^{n}\in C^{r}(\body,\rthree)$,
and let $\gd>0$. We show that
\begin{equation}
\Big|\sum_{j}\nu^{\v v^{j}}(A_{j})\Big|\les K\max_{j,p,\ga}\ \sup_{x\in\mathcal{U}_{\gd}(A_{j})}\abs{\bdry^{\ga}v_{p}^{j}(x)}.\label{eq:sumbound}
\end{equation}
We may assume that the sets $A_{j}$ are nonempty. By (F2), there
are disjoint subbodies $\mathcal{P}_{jk}\to A_{j}$ that lie in $\mathcal{U}_{\gd}(A_{j})$
for all large $k$. For such $k$, let $\psi_{1},\dots,\psi_{n}$
be smooth functions with disjoint supports such that $\psi_{j}=1$
on a neighborhood of $\mathcal{P}_{jk}$, and let $\v u_{k}=\sum_{j}\psi_{j}\v v^{j}$.
Then $\v u_{k}\in C^{r}(\body,\rthree)$, and $\v u_{k}$ coincides
with $\v v^{j}$ on a neighborhood of $\mathcal{P}_{jk}$. The union
$\mathcal{P}_{k}$ of the subbodies $\mathcal{P}_{jk}$ is a subbody,
and (C1) and (C3) give
\[
\Big|\sum_{j}F_{\mathcal{P}_{jk}}(\v v^{j})\Big|=\abs{F_{\mathcal{P}_{k}}(\v u_{k})}\les K\norm{\v u_{k}}_{r,\mathcal{P}_{k}}=K\max_{j}\norm{\v v^{j}}_{r,\mathcal{P}_{jk}}.
\]
Since $\mathcal{P}_{jk}\subset\mathcal{U}_{\gd}(A_{j})$, the right-hand
side is bounded by the right-hand side of (\ref{eq:sumbound}). As
$k\to\infty$, $F_{\mathcal{P}_{jk}}(\v v^{j})\to\nu^{\v v^{j}}(A_{j})$
by Theorem~\ref{thm:extension}, and (\ref{eq:sumbound}) follows.

\emph{Step 2. Approximations of jets.} Let $g\in C(\body)^{N}$ and
$\eps>0$. By an $\eps$-approximation of $g$, we mean a partition
of $\body$ into disjoint sets $A_{1},\dots,A_{n}\in\mathcal{A}$,
together with polynomial fields $\v s^{1},\dots,\v s^{n}$ of degree
at most $r$ and a number $\gd>0$, such that
\begin{equation}
\abs{\bdry^{\ga}s_{p}^{j}(x)-g_{p\ga}(x)}\les\eps\qquad\text{for all }j,p,\ga\text{ and all }x\in\mathcal{U}_{\gd}(A_{j}).\label{eq:epsapprox}
\end{equation}
The proof of the lemma above gives an $\eps$-approximation of $g$
for every $\eps>0$, since the estimate obtained there holds at every
point of $\body$ at distance less than $\gd$ from $A_{j}$. A refinement
of the partition, with the field $\v s^{j}$ on each subset of $A_{j}$,
and a smaller $\gd$ give again an $\eps$-approximation. For an $\eps$-approximation
$D$ of $g$ and $A\in\mathcal{A}$, let
\[
\Lambda_{A}(D)=\sum_{j}\nu^{\v s^{j}}(A_{j}\cap A).
\]

\emph{Step 3. The functionals} $\Phi_{A}$. Let $D$ and $D'$ be
an $\eps$-approximation and an $\eps'$-approximation of $g$, with
the sets $A_{j}$ and $A'_{l}$, the fields $\v s^{j}$ and $\v s'{}^{l}$,
and the numbers $\gd$ and $\gd'$, and let $A\in\mathcal{A}$. The
sets $A_{j}\cap A'_{l}\cap A$ are disjoint and belong to $\mathcal{A}$,
and the additivity and the linearity of the measures give
\[
\Lambda_{A}(D)-\Lambda_{A}(D')=\sum_{j,l}\nu^{\v s^{j}-\v s'{}^{l}}(A_{j}\cap A'_{l}\cap A).
\]
A point at distance less than $\min\{\gd,\gd'\}$ from $A_{j}\cap A'_{l}$
belongs to $\mathcal{U}_{\gd}(A_{j})\cap\mathcal{U}_{\gd'}(A'_{l})$,
where $\abs{\bdry^{\ga}(s_{p}^{j}-s'{}_{p}^{l})}\les\eps+\eps'$ by
(\ref{eq:epsapprox}). By (\ref{eq:sumbound}),
\[
\abs{\Lambda_{A}(D)-\Lambda_{A}(D')}\les K(\eps+\eps').
\]
Hence, for every choice of $\eps$-approximations $D_{\eps}$ of $g$,
the limit
\[
\Phi_{A}(g)=\lim_{\eps\to0}\Lambda_{A}(D_{\eps})
\]
exists and is independent of the choice, and $\abs{\Phi_{A}(g)-\Lambda_{A}(D)}\les K\eps$
for every $\eps$-approximation $D$ of $g$. The functionals $\Phi_{A}$
have the following properties.

(a) Linearity. Let $D$ and $D'$ be $\eps$-approximations of $g$
and $h$. The common refinement of their partitions, with the fields
$a\v s^{j}+b\v s'{}^{l}$ and the number $\min\{\gd,\gd'\}$, is an
$(\abs a+\abs b)\eps$-approximation of $ag+bh$, and, by the linearity
of $\v v\mapsto\nu^{\v v}$, its value of $\Lambda_{A}$ is $a\Lambda_{A}(D)+b\Lambda_{A}(D')$.
Letting $\eps\to0$ gives $\Phi_{A}(ag+bh)=a\Phi_{A}(g)+b\Phi_{A}(h)$.

(b) Additivity. If $A,A'\in\mathcal{A}$ are disjoint, then $\Lambda_{A\cup A'}(D)=\Lambda_{A}(D)+\Lambda_{A'}(D)$,
and in the limit $\Phi_{A\cup A'}(g)=\Phi_{A}(g)+\Phi_{A'}(g)$.

(c) A bound. Let $A_{1},\dots,A_{m}\in\mathcal{A}$ be disjoint, let
$g^{1},\dots,g^{m}\in C(\body)^{N}$, and let $\eta>0$. Then
\begin{equation}
\Big|\sum_{i}\Phi_{A_{i}}(g^{i})\Big|\les K\max_{i}\ \sup_{x\in\mathcal{U}_{\eta}(A_{i})}\abs{g^{i}(x)}.\label{eq:Phibound}
\end{equation}
Indeed, let $D^{i}$ be $\eps$-approximations of $g^{i}$ with $\gd\les\eta$,
and pass to a common refinement $\{C_{l}\}$ of their partitions,
keeping the fields of each $D^{i}$. Then $\sum_{i}\Lambda_{A_{i}}(D^{i})$
is a sum of terms $\nu^{\v s}(C_{l}\cap A_{i})$, where $\v s$ is
the field of $D^{i}$ on the set of its partition that contains $C_{l}$.
By (\ref{eq:epsapprox}), the derivatives of $\v s$ of orders up
to $r$ are bounded by $\abs{g^{i}}+\eps$ on $\mathcal{U}_{\gd}(C_{l}\cap A_{i})\subset\mathcal{U}_{\eta}(A_{i})$,
and (\ref{eq:sumbound}) gives
\[
\Big|\sum_{i}\Lambda_{A_{i}}(D^{i})\Big|\les K\Big(\max_{i}\ \sup_{x\in\mathcal{U}_{\eta}(A_{i})}\abs{g^{i}(x)}+\eps\Big).
\]
Since $\abs{\sum_{i}\Phi_{A_{i}}(g^{i})-\sum_{i}\Lambda_{A_{i}}(D^{i})}\les mK\eps$,
letting $\eps\to0$ gives (\ref{eq:Phibound}). In particular, $\abs{\Phi_{A}(g)}\les K\norm g$
for every $A\in\mathcal{A}$.

(d) Jets of fields. Let $\v w\in C^{r}(\body,\rthree)$ and $g_{p\ga}=\bdry^{\ga}w_{p}$.
Then $\Phi_{A}(g)=\nu^{\v w}(A)$ for every $A\in\mathcal{A}$. Indeed,
for an $\eps$-approximation $D$ of $g$,
\[
\Lambda_{A}(D)-\nu^{\v w}(A)=\sum_{j}\nu^{\v s^{j}-\v w}(A_{j}\cap A),
\]
and (\ref{eq:epsapprox}) and (\ref{eq:sumbound}) give $\abs{\Lambda_{A}(D)-\nu^{\v w}(A)}\les K\eps$.

(e) Continuity. If $\mathcal{P}_{i}\to A\in\mathcal{A}$, then $\Phi_{\mathcal{P}_{i}}(g)\to\Phi_{A}(g)$.
Indeed, for an $\eps$-approximation $D$ of $g$, $\chi_{A_{j}\cap\mathcal{P}_{i}}\to\chi_{A_{j}\cap A}$
pointwise, and the dominated convergence theorem gives $\Lambda_{\mathcal{P}_{i}}(D)\to\Lambda_{A}(D)$.
In addition, $\abs{\Phi_{\mathcal{P}_{i}}(g)-\Lambda_{\mathcal{P}_{i}}(D)}\les K\eps$
for all $i$, and $\eps$ is arbitrary.

\emph{Step 4. The measures.} By (a) and (c), $\Phi_{\body}$ is a
linear functional on $C(\body)^{N}$ with $\abs{\Phi_{\body}(g)}\les K\norm g$.
The Riesz representation theorem, applied to its restriction to each
component, gives bounded Borel measures $\gs_{p\ga}$ such that
\begin{equation}
\Phi_{\body}(g)=\sum_{p,\ga}\int_{\body}g_{p\ga}\,\dee{\gs_{p\ga}}\qquad\text{for every }g\in C(\body)^{N}.\label{eq:Riesz}
\end{equation}
We show that $\Phi_{A}(g)=\sum_{p,\ga}\int_{A}g_{p\ga}\,\dee{\gs_{p\ga}}$
for every $A\in\mathcal{A}$. For a fixed $g$, the set function $\mathcal{P}\mapsto\Phi_{\mathcal{P}}(g)$
on subbodies satisfies (S1) by (b), (S2) by (e) and (S3) by (c). By
Theorem~\ref{thm:extension}, there is a Borel measure $m^{g}$ such
that $m^{g}(A)=\Phi_{A}(g)$ for every $A\in\mathcal{A}$. Let $\vph\in C(\body)$,
let $\go_{\vph}$ be a modulus of continuity of $\vph$, and, for
$\gd>0$, let $A_{1},\dots,A_{n}$ be the partition of $\body$ into
sets of $\mathcal{A}$ of diameter less than $\gd$ used in the proof
of the lemma. Choose $x_{j}\in A_{j}$. By (a) and (b),
\[
\Phi_{\body}(\vph g)=\sum_{j}\vph(x_{j})\,\Phi_{A_{j}}(g)+\sum_{j}\Phi_{A_{j}}\big((\vph-\vph(x_{j}))g\big).
\]
A point of $\mathcal{U}_{\gd}(A_{j})$ is at distance less than $2\gd$
from $x_{j}$, and (\ref{eq:Phibound}) with $\eta=\gd$ bounds the
second sum by $K\go_{\vph}(2\gd)\norm g$. The first sum is $\sum_{j}\vph(x_{j})\,m^{g}(A_{j})$,
which differs from $\int_{\body}\vph\,\dee{m^{g}}$ by at most $\go_{\vph}(\gd)\abs{m^{g}}(\body)$.
Letting $\gd\to0$, we obtain $\Phi_{\body}(\vph g)=\int_{\body}\vph\,\dee{m^{g}}$.
By (\ref{eq:Riesz}), $\Phi_{\body}(\vph g)=\sum_{p,\ga}\int_{\body}\vph g_{p\ga}\,\dee{\gs_{p\ga}}$.
Thus, $m^{g}$ and the measure $A\mapsto\sum_{p,\ga}\int_{A}g_{p\ga}\,\dee{\gs_{p\ga}}$
have the same integrals for all continuous functions, and by the uniqueness
in the Riesz representation theorem, they are equal.

\emph{Step 5. Conclusion.} Let $\v w\in C^{r}(\body,\rthree)$ and
$g_{p\ga}=\bdry^{\ga}w_{p}$. For a subbody $\mathcal{P}$, (d) and
Step 4 give
\[
F_{\mathcal{P}}(\v w)=\nu^{\v w}(\mathcal{P})=\Phi_{\mathcal{P}}(g)=m^{g}(\mathcal{P})=\sum_{\abs{\ga}\les r}\int_{\mathcal{P}}\bdry^{\ga}w_{p}\,\dee{\gs_{p\ga}},
\]
which is (\ref{eq:stressmeasures}). In this way, all the hyperstress
measures are obtained at once from the single functional $\Phi_{\body}$,
without the recursion (\ref{eq:recursion}). By the uniqueness part
of the theorem, they coincide with the measures constructed recursively.

\end{detailsbox}

\begin{rem}
\label{rem:order1}For $r=1$, the hyperstress measures consist of
the measures $\v r=(\gs_{p0})$ of order zero, which form the self-force,
and the stress measures $\gs_{pi}$, $i=1,2,3$, which act on $\bdry^{i}w_{p}=\bdry w_{p}/\bdry x_{i}$,
so that
\begin{equation}
F_{\mathcal{P}}(\v w)=\int_{\mathcal{P}}w_{p}\,\dee{r_{p}}+\int_{\mathcal{P}}w_{p,i}\,\dee{\gs_{pi}}.\label{eq:order1}
\end{equation}
 For a constant field $\v w=\v e_{q}$, $F_{\mathcal{P}}(\v e_{q})=r_{q}(\mathcal{P})$.
Hence, the self-force is the resultant force, and the forces are balanced
on every subbody if and only if $\v r=0$. For a rigid rotation, $w_{p}=\epsilon_{pjk}\go_{j}x_{k}$,
we have $w_{p,i}=\epsilon_{pji}\go_{j}$, and if $\v r=0$, the virtual
power of a rigid rotation vanishes on every subbody if and only if
the stress measure is symmetric, $\gs_{pi}=\gs_{ip}$.
\end{rem}

\section{Hyperstress fields as Radon\textendash Nikodym derivatives}

\label{sec:RN}

The hyperstress measures of a consistent force system may be singular
with respect to the volume measure, as in the example of a membrane
in Section~\ref{sec:examples}. In this section, we give conditions
on the force system under which the hyperstress measures have densities,
and we express the densities in terms of the forces. The central result
is Theorem~\ref{thm:pointwise}, by which the forces on small balls
determine the hyperstress fields of every order. We consider the following
conditions.
\begin{assumption}
\label{ass:acvb}
\begin{enumerate}
\item[(C4)] \emph{Uniform absolute continuity.} For every $\eps>0$, there is
$\gd>0$ such that $\abs{F_{\mathcal{P}}(\v w)}\les\eps\norm{\v w}_{r,\mathcal{P}}$
for every subbody $\mathcal{P}$ with $V(\mathcal{P})<\gd$ and every
$\v w\in C^{r}(\body,\rthree)$.
\item[(C5)] \emph{Volume bound.} There is $K$ such that
\begin{equation}
\abs{F_{\mathcal{P}}(\v w)}\les K\,V(\mathcal{P})\,\norm{\v w}_{r,\mathcal{P}}\label{eq:C5}
\end{equation}
for every subbody $\mathcal{P}$ and every $\v w\in C^{r}(\body,\rthree)$.
\end{enumerate}
\end{assumption}

Condition (C5) implies (C3) and (C4).
\begin{thm}
\label{thm:ac}Let $\{F_{\mathcal{P}}\}$ be a consistent force system
of order $r$ with hyperstress measures $\gs_{p\ga}$. Then $\gs_{p\ga}\ll\mathcal{L}^{3}$
for all $p$ and $\ga$ if and only if (C4) holds. In this case, the
Radon\textendash Nikodym derivatives $S_{p\ga}=\dee{\gs_{p\ga}}/\dee{\mathcal{L}^{3}}\in\lp 1(\body)$
represent the force system in the form
\begin{equation}
F_{\mathcal{P}}(\v w)=\int_{\mathcal{P}}\sum_{\abs{\ga}\les r}S_{p\ga}\,\bdry^{\ga}w_{p}\dV.\label{eq:stressfields}
\end{equation}
\end{thm}

\begin{proof}
We first show that (C4) is necessary. Assume that the hyperstress
measures are absolutely continuous, and let $\gl=\sum_{p,\ga}\abs{\gs_{p\ga}}$.
Then $\gl\ll\mathcal{L}^{3}$, and since $\gl$ is finite, for every
$\eps>0$ there is $\gd>0$ such that $\gl(A)<\eps$ whenever $V(A)<\gd$.
By (\ref{eq:stressmeasures}),
\[
\abs{F_{\mathcal{P}}(\v w)}\les\sum_{p,\ga}\abs{\gs_{p\ga}}(\mathcal{P})\,\norm{\v w}_{r,\mathcal{P}}=\gl(\mathcal{P})\norm{\v w}_{r,\mathcal{P}},
\]
and (C4) follows.

\begin{detailsbox}

\subsection*{Details on the necessity of (C4)}

The total variation of a measure that is absolutely continuous with
respect to $\mathcal{L}^{3}$ is absolutely continuous as well, since
$\abs{\gs}(A)$ is the supremum of the sums $\sum_{j}\abs{\gs(A_{j})}$
over the finite partitions of $A$, and every term vanishes when $V(A)=0$.
Hence, $\gl\ll\mathcal{L}^{3}$. We show the $\eps$\textendash $\gd$
form of absolute continuity for the finite measure $\gl$. Suppose
that it fails. Then there are $\eps>0$ and Borel sets $A_{n}$ with
$V(A_{n})<2^{-n}$ and $\gl(A_{n})\ges\eps$. Let $A=\bigcap_{m}\bigcup_{n\ges m}A_{n}$.
Then $V(A)\les\sum_{n\ges m}2^{-n}=2^{1-m}$ for every $m$, so that
$V(A)=0$. Since $\gl$ is finite and the sets $\bigcup_{n\ges m}A_{n}$
decrease to $A$, we have $\gl(A)=\lim_{m}\gl(\bigcup_{n\ges m}A_{n})\ges\eps$,
which contradicts $\gl\ll\mathcal{L}^{3}$.

For the displayed inequality, the definition (\ref{eq:Crnorm}) of
the norm gives, for each $p$ and $\ga$,
\[
\Big|\int_{\mathcal{P}}\bdry^{\ga}w_{p}\,\dee{\gs_{p\ga}}\Big|\les\int_{\mathcal{P}}\abs{\bdry^{\ga}w_{p}}\,\dee{\abs{\gs_{p\ga}}}\les\norm{\v w}_{r,\mathcal{P}}\abs{\gs_{p\ga}}(\mathcal{P}).
\]
Summing over $p$ and $\ga$ and using $\gl(\mathcal{P})<\eps$ for
$V(\mathcal{P})<\gd$ gives $\abs{F_{\mathcal{P}}(\v w)}\les\eps\norm{\v w}_{r,\mathcal{P}}$,
which is (C4).

\end{detailsbox}

We now show that (C4) is sufficient. Assume (C4), and let $M$ be
a bound for $\norm{\v w_{q\ga}}_{r,\body}$, $q=1,2,3$, $\abs{\ga}\les r$,
for the fields $\v w_{q\ga}$ of (\ref{eq:monomials}), and let $\nu_{q\ga}$
be the measure that extends the set function $\mathcal{P}\mapsto F_{\mathcal{P}}(\v w_{q\ga})$
by Theorem~\ref{thm:extension}. We begin by showing that $\nu_{q\ga}\ll\mathcal{L}^{3}$.
Given $\eps>0$, let $\gd$ be as in (C4). If $A\in\mathcal{A}$ and
$V(A)<\gd/2$, and $\mathcal{P}_{i}\to A$, then $V(\mathcal{P}_{i})<\gd$
for large $i$, and $\abs{\nu_{q\ga}(A)}=\lim_{i}\abs{F_{\mathcal{P}_{i}}(\v w_{q\ga})}\les M\eps$.
Let $A$ be a Borel set with $V(A)=0$ and let $0<\eta<\min\{\eps,\gd/2\}$.
By Lemma~\ref{lem:approx} with $\gl=\abs{\nu_{q\ga}}+\mathcal{L}^{3}$,
there is $A'\in\mathcal{A}$ with $\gl(A\triangle A')<\eta$. Then
$V(A')<\gd/2$, and
\[
\abs{\nu_{q\ga}(A)}\les\abs{\nu_{q\ga}(A')}+\abs{\nu_{q\ga}}(A\triangle A')\les M\eps+\eps.
\]
Hence, $\nu_{q\ga}(A)=0$. Now, by (\ref{eq:recursion}) and the uniqueness
in Theorem~\ref{thm:extension}, the measures satisfy
\begin{equation}
\gs_{q\ga}=\nu_{q\ga}-\sum_{\gb<\ga}\frac{x^{\ga-\gb}}{(\ga-\gb)!}\,\gs_{q\gb},\label{eq:recursion-measures}
\end{equation}
where $f\gs$ denotes the measure $A\mapsto\int_{A}f\dee{\gs}$. If
$\gs_{q\gb}\ll\mathcal{L}^{3}$ for all $\gb<\ga$, then the right-hand
side is absolutely continuous, and induction on $\abs{\ga}$ completes
the proof. The representation (\ref{eq:stressfields}) is (\ref{eq:stressmeasures})
with $\dee{\gs_{p\ga}}=S_{p\ga}\dV$.
\end{proof}
\begin{detailsbox}

\subsection*{Details on the sufficiency of (C4)}

The bound $M$ exists because the fields $\v w_{q\ga}$ are polynomials
and $\body$ is compact. For a fixed field, the set function $\mathcal{P}\mapsto F_{\mathcal{P}}(\v w_{q\ga})$
satisfies (S1)\textendash (S3), and Theorem~\ref{thm:extension}
provides $\nu_{q\ga}$, with $\nu_{q\ga}(A)=\lim_{i}F_{\mathcal{P}_{i}}(\v w_{q\ga})$
for $A\in\mathcal{A}$ and $\mathcal{P}_{i}\to A$.

For $A\in\mathcal{A}$ with $V(A)<\gd/2$, the dominated convergence
theorem gives $V(\mathcal{P}_{i})\to V(A)$, as in the details of
Theorem~\ref{thm:RN-set}. Hence, $V(\mathcal{P}_{i})<\gd$ for large
$i$, and (C4) gives $\abs{F_{\mathcal{P}_{i}}(\v w_{q\ga})}\les\eps\norm{\v w_{q\ga}}_{r,\mathcal{P}_{i}}\les M\eps$.
Passing to the limit, $\abs{\nu_{q\ga}(A)}\les M\eps$. For a Borel
set $A$ with $V(A)=0$, the set $A'\in\mathcal{A}$ of Lemma~\ref{lem:approx}
satisfies $V(A')\les V(A)+V(A\triangle A')<\eta<\gd/2$, and the previous
case applies to $A'$. Then
\[
\abs{\nu_{q\ga}(A)}\les\abs{\nu_{q\ga}(A')}+\abs{\nu_{q\ga}}(A\triangle A')\les M\eps+\eta\les(M+1)\eps,
\]
and, $\eps$ being arbitrary, $\nu_{q\ga}(A)=0$.

For the relation (\ref{eq:recursion-measures}), both sides are bounded
Borel measures. They agree on every subbody by (\ref{eq:recursion}),
and by the uniqueness in Theorem~\ref{thm:extension}, they agree
on all Borel sets. For a bounded Borel function $f$ and a measure
$\gs\ll\mathcal{L}^{3}$, the measure $f\gs$ is absolutely continuous,
since $\abs{\int_{A}f\,\dee{\gs}}\les\sup\abs f\,\abs{\gs}(A)=0$
when $V(A)=0$. The induction starts with $\gs_{q0}=\nu_{q0}$, which
is absolutely continuous, and each step uses that the right-hand side
of (\ref{eq:recursion-measures}) is a finite sum of absolutely continuous
measures.

\end{detailsbox}
\begin{thm}
\label{thm:bounded}Let $\{F_{\mathcal{P}}\}$ be a consistent force
system of order $r$. The hyperstress measures are absolutely continuous
with Radon\textendash Nikodym derivatives $S_{p\ga}\in\linf(\body)$
if and only if (C5) holds. In this case,
\begin{equation}
\abs{F_{\mathcal{P}}(\v w)}\les K'\int_{\mathcal{P}}\sum_{p,\,\abs{\ga}\les r}\abs{\bdry^{\ga}w_{p}}\dV\label{eq:L1bound}
\end{equation}
with $K'=\max_{p,\ga}\norm{S_{p\ga}}_{\linf}$.
\end{thm}

\begin{proof}
We first show that bounded densities imply (C5). If $S_{p\ga}\in\linf(\body)$,
then (\ref{eq:stressfields}) gives (\ref{eq:L1bound}), and (\ref{eq:L1bound})
implies (C5) with $K$ equal to $K'$ times the number of pairs $(p,\ga)$.
We now show that (C5) implies bounded densities. Assume (C5). Then
(C4) holds, and Theorem~\ref{thm:ac} gives the densities. The set
function $\mathcal{P}\mapsto F_{\mathcal{P}}(\v w_{q\ga})$ satisfies
(S4) with the constant $KM$, and by Theorem~\ref{thm:RN-set} the
density of $\nu_{q\ga}$ is bounded. Since the polynomials $x^{\ga-\gb}/(\ga-\gb)!$
are bounded on $\body$, the relation (\ref{eq:recursion-measures})
for the densities,
\begin{equation}
S_{q\ga}=\frac{\dee{\nu_{q\ga}}}{\dee{\mathcal{L}^{3}}}-\sum_{\gb<\ga}\frac{x^{\ga-\gb}}{(\ga-\gb)!}\,S_{q\gb},\label{eq:recursion-densities}
\end{equation}
shows by induction that $S_{q\ga}\in\linf(\body)$.
\end{proof}
\begin{detailsbox}

\subsection*{Details on the proof}

\emph{From the densities to (\ref{eq:L1bound}).} By (\ref{eq:stressfields}),
\[
\abs{F_{\mathcal{P}}(\v w)}\les\int_{\mathcal{P}}\sum_{p,\ga}\abs{S_{p\ga}}\,\abs{\bdry^{\ga}w_{p}}\dV\les K'\int_{\mathcal{P}}\sum_{p,\ga}\abs{\bdry^{\ga}w_{p}}\dV.
\]

\emph{From (\ref{eq:L1bound}) to (C5).} For $x\in\mathcal{P}$, each
term satisfies $\abs{\bdry^{\ga}w_{p}(x)}\les\norm{\v w}_{r,\mathcal{P}}$.
If $N$ is the number of pairs $(p,\ga)$, then
\[
\int_{\mathcal{P}}\sum_{p,\ga}\abs{\bdry^{\ga}w_{p}}\dV\les N\,V(\mathcal{P})\,\norm{\v w}_{r,\mathcal{P}},
\]
and (C5) holds with $K=NK'$.

\emph{From (C5) to (C4).} Given $\eps>0$, let $\gd=\eps/K$. If $V(\mathcal{P})<\gd$,
then $\abs{F_{\mathcal{P}}(\v w)}\les K\,V(\mathcal{P})\norm{\v w}_{r,\mathcal{P}}\les\eps\norm{\v w}_{r,\mathcal{P}}$.

\emph{Bounded densities.} By (C5), $\abs{F_{\mathcal{P}}(\v w_{q\ga})}\les K\,V(\mathcal{P})\norm{\v w_{q\ga}}_{r,\mathcal{P}}\les KM\,V(\mathcal{P})$,
which is (S4) with the constant $KM$. Theorem~\ref{thm:RN-set}
gives $\abs{\dee{\nu_{q\ga}}/\dee{\mathcal{L}^{3}}}\les KM$ almost
everywhere. The density of the measure $f\gs_{q\gb}$ is $fS_{q\gb}$,
since $\int_{A}f\,\dee{\gs_{q\gb}}=\int_{A}fS_{q\gb}\dV$. Taking
densities in (\ref{eq:recursion-measures}) gives (\ref{eq:recursion-densities})
almost everywhere. Let $c$ bound the polynomials $\abs{x^{\ga-\gb}/(\ga-\gb)!}$
on $\body$ for all $\gb<\ga$, $\abs{\ga}\les r$. Then $\abs{S_{q0}}\les KM$,
and if $\abs{S_{q\gb}}\les C_{\gb}$ for $\gb<\ga$,
\[
\abs{S_{q\ga}}\les KM+c\sum_{\gb<\ga}C_{\gb}
\]
almost everywhere. By induction on $\abs{\ga}$, all densities are
bounded.

\end{detailsbox}

The volume bound (C5) involves the supremum norm, while the consequence
(\ref{eq:L1bound}) involves an integral norm. Thus, the two bounds
are equivalent for consistent force systems. An integral bound of
the form (\ref{eq:L1bound}), with general measures in place of the
volume, is the hypothesis on the power in \cite{DMM06}, and in \cite{BMM06}
for the first order. For diffused subbodies, it is shown in \cite[Rem.~2.2]{DMM08}
that a bound of this type implies that the representing measures are
absolutely continuous with respect to the given measures, with bounded
densities. For $r=1$ and contact forces, the condition (C5) is of
the type of the balanced powers of \cite{MM03}, which are bounded
by the supremum norms of the velocity and of its gradient.

We now show that the Radon\textendash Nikodym derivatives can be computed
from the forces on small balls. For $x$ in the interior of $\body$
and small $\rho>0$, the closed ball $B_{\rho}(x)$ is a subbody of
$\body$. For $p=1,2,3$ and $\abs{\ga}\les r$, let
\begin{equation}
\v w_{p\ga}^{x}(y)=\frac{(y-x)^{\ga}}{\ga!}\,\v e_{p}\label{eq:wx}
\end{equation}
be the monomial fields centered at $x$. Recall that every Borel measure
$\gs$ on $\body$ has a unique Lebesgue decomposition $\gs=\gs^{a}+\gs^{s}$
into a part $\gs^{a}\ll\mathcal{L}^{3}$ and a part $\gs^{s}$ which
is singular with respect to $\mathcal{L}^{3}$.
\begin{thm}
\label{thm:pointwise}Let $\{F_{\mathcal{P}}\}$ be a consistent force
system of order $r$ with hyperstress measures $\gs_{p\ga}$, and
let $S_{p\ga}$ be the Radon\textendash Nikodym derivative of $\gs_{p\ga}^{a}$.
Then, for $\mathcal{L}^{3}$-almost every $x\in\body$,
\begin{equation}
S_{p\ga}(x)=\lim_{\rho\to0}\frac{F_{B_{\rho}(x)}(\v w_{p\ga}^{x})}{V(B_{\rho}(x))}\label{eq:pointwise}
\end{equation}
for all $p$ and $\ga$. In particular, if (C4) holds, (\ref{eq:pointwise})
gives the hyperstress fields of (\ref{eq:stressfields}). If the hyperstress
measures have continuous densities $S_{p\ga}$ on $\body$, then (\ref{eq:pointwise})
holds at every interior point $x$ of $\body$, uniformly on compact
subsets of the interior.
\end{thm}

\begin{proof}
By (\ref{eq:stressmeasures}) and $\bdry^{\gb}\big((y-x)^{\ga}/\ga!\big)=(y-x)^{\ga-\gb}/(\ga-\gb)!$
for $\gb\les\ga$,
\[
F_{B_{\rho}(x)}(\v w_{p\ga}^{x})=\gs_{p\ga}(B_{\rho}(x))+\sum_{\gb<\ga}\int_{B_{\rho}(x)}\frac{(y-x)^{\ga-\gb}}{(\ga-\gb)!}\,\dee{\gs_{p\gb}}(y).
\]
For $y\in B_{\rho}(x)$, $\abs{(y-x)^{\ga-\gb}}\les\rho^{\abs{\ga-\gb}}$,
and each term of the sum is bounded by $\rho^{\abs{\ga-\gb}}\abs{\gs_{p\gb}}(B_{\rho}(x))$.
By the differentiation theorem for Radon measures \cite[Sect.~1.6]{EG92},
\cite[Thm.~3.22]{Fol99}, for $\mathcal{L}^{3}$-almost every $x$,
\[
\lim_{\rho\to0}\frac{\gs_{p\ga}(B_{\rho}(x))}{V(B_{\rho}(x))}=S_{p\ga}(x),\qquad\lim_{\rho\to0}\frac{\abs{\gs_{p\gb}}(B_{\rho}(x))}{V(B_{\rho}(x))}<\infty,
\]
since the singular part does not contribute to the limit almost everywhere.
There are finitely many indices, and the boundary of $\body$ has
volume zero. Hence, for almost every $x$, the terms with $\gb<\ga$
divided by $V(B_{\rho}(x))$ tend to zero, and (\ref{eq:pointwise})
follows.

Assume now that the densities $S_{p\ga}$ are continuous on $\body$.
Let $\omega$ be a common modulus of continuity and let $m$ be a
common bound of the functions $|S_{p\ga}|$. For a compact subset
$C$ of the interior of $\body$, let $\rho\les1$ be smaller than
the distance from $C$ to $\bdry\body$. For every $x\in C$, the
expansion above and the bounds on its terms give
\[
\Big|\frac{F_{B_{\rho}(x)}(\v w_{p\ga}^{x})}{V(B_{\rho}(x))}-S_{p\ga}(x)\Big|\les\omega(\rho)+m\sum_{\gb<\ga}\rho^{|\ga-\gb|}.
\]
The right-hand side does not depend on $x$ and tends to zero as $\rho\to0$.
\end{proof}
\begin{detailsbox}

\subsection*{Details on the expansion of the force on a ball}

The field $\v w_{p\ga}^{x}$ has the single nonzero component $(y-x)^{\ga}/\ga!$,
the $p$th one. The computation in the details of Theorem~\ref{thm:stressmeasures},
with $y-x$ in place of $x$, gives $\bdry^{\gb}\big((y-x)^{\ga}/\ga!\big)=(y-x)^{\ga-\gb}/(\ga-\gb)!$
for $\gb\les\ga$, and zero otherwise. Substituting in (\ref{eq:stressmeasures})
gives the displayed expansion, whose term with $\gb=\ga$ is $\gs_{p\ga}(B_{\rho}(x))$.
For a multi-index $\ggm$ and $y\in B_{\rho}(x)$, each factor satisfies
$\abs{y_{i}-x_{i}}\les\abs{y-x}\les\rho$, and
\[
\abs{(y-x)^{\ggm}}=\prod_{i=1}^{3}\abs{y_{i}-x_{i}}^{\ggm_{i}}\les\rho^{\abs{\ggm}}.
\]
Since $(\ga-\gb)!\ges1$,
\[
\Big|\int_{B_{\rho}(x)}\frac{(y-x)^{\ga-\gb}}{(\ga-\gb)!}\,\dee{\gs_{p\gb}}(y)\Big|\les\rho^{\abs{\ga-\gb}}\,\abs{\gs_{p\gb}}(B_{\rho}(x)).
\]
For $r=1$, the multi-indices are $\ga=0$, with $\v w_{p0}^{x}=\v e_{p}$,
and $\ga=i$, the multi-index of Section~\ref{sec:setting}, with
$\v w_{pi}^{x}(y)=(y_{i}-x_{i})\v e_{p}$, which gives (\ref{eq:pointwise1}).
In the second case, the only term with $\gb<\ga$ is $\int_{B_{\rho}(x)}(y_{i}-x_{i})\,\dee{r_{p}}$,
which is bounded by $\rho\,\abs{r_{p}}(B_{\rho}(x))$. This is the
sense in which the contribution of the self-force is of higher order
in $\rho$.

\end{detailsbox}

\begin{detailsbox}

\subsection*{Details on the passage to the limit}

We extend the measures by zero outside $\body$. The differentiation
theorem states that, for a finite Borel measure $\mu$ on $\rthree$
with Lebesgue decomposition $\mu=g\,\mathcal{L}^{3}+\mu^{s}$,
\[
\lim_{\rho\to0}\frac{\mu(B_{\rho}(x))}{V(B_{\rho}(x))}=g(x)\qquad\text{for }\mathcal{L}^{3}\text{-almost every }x.
\]
We apply it to each measure $\gs_{p\ga}$, whose limit is $S_{p\ga}(x)$,
and to each positive measure $\abs{\gs_{p\gb}}$, whose limit is finite
almost everywhere. Let $Z$ be the union of the finitely many exceptional
sets and of $\bdry\body$. The boundary is a compact smooth surface,
and $V(Z)=0$. For $x\in\body\setminus Z$, the point $x$ is interior,
and $B_{\rho}(x)\subset\body$ for small $\rho$. Dividing the expansion
by $V(B_{\rho}(x))$,
\begin{gather*}
\frac{F_{B_{\rho}(x)}(\v w_{p\ga}^{x})}{V(B_{\rho}(x))}=\frac{\gs_{p\ga}(B_{\rho}(x))}{V(B_{\rho}(x))}+\sum_{\gb<\ga}E_{\gb}(\rho),\\
\abs{E_{\gb}(\rho)}\les\rho^{\abs{\ga-\gb}}\frac{\abs{\gs_{p\gb}}(B_{\rho}(x))}{V(B_{\rho}(x))}.
\end{gather*}
The first term tends to $S_{p\ga}(x)$. For $\gb<\ga$, we have $\abs{\ga-\gb}\ges1$,
the quotient in the bound on $E_{\gb}(\rho)$ has a finite limit,
and $E_{\gb}(\rho)\to0$.

\end{detailsbox}

For $r=1$, (\ref{eq:pointwise}) gives the self-force density and
the stress,
\begin{equation}
r_{p}(x)=\lim_{\rho\to0}\frac{F_{B_{\rho}(x)}(\v e_{p})}{V(B_{\rho}(x))},\qquad\gs_{pi}(x)=\lim_{\rho\to0}\frac{F_{B_{\rho}(x)}\big((y_{i}-x_{i})\v e_{p}\big)}{V(B_{\rho}(x))}.\label{eq:pointwise1}
\end{equation}
We interpret the second formula as follows. The field $(y_{i}-x_{i})\v e_{p}$
vanishes at $x$ and has a constant gradient, and the stress component
$\gs_{pi}(x)$ is the virtual power per unit volume of the forces
on a small ball for this velocity field. The contribution of the self-force
is of higher order in $\rho$, since the field vanishes at the center.

The same interpretation holds for every order. At the point $x$,
the derivative $\partial^{\ga}$ of the $p$th component of $\v w_{p\ga}^{x}$
is equal to $1$, and all the other derivatives of $\v w_{p\ga}^{x}$
vanish. Hence, this field selects the component $S_{p\ga}(x)$, which
is the virtual power per unit volume of the forces on a small ball
for the field $\v w_{p\ga}^{x}$. In a ball of radius $\rho$, the
contribution of a hyperstress component $S_{p\gb}$ with $\gb<\ga$
is of order $\rho^{|\ga-\gb|}$ relative to the volume, and the components
with other indices do not contribute. In this way, the forces on small
balls determine the hyperstresses of all orders separately.

For $r=1$ and forces of the classical form (\ref{eq:classical})
with $\v t_{\mathcal{P}}=\gs\v n$, the numerator in the second formula
of (\ref{eq:pointwise1}) is
\[
\int_{B_{\rho}(x)}(y_{i}-x_{i})b_{p}\dV+\int_{\bdry B_{\rho}(x)}(y_{i}-x_{i})t_{p}\dA,
\]
and for balanced forces its quotient by the volume is the classical
expression for the mean stress in the ball. Theorem~\ref{thm:pointwise}
extends this relation to forces of any order, without a representation
of the forces by body forces and tractions and without the assumption
of balance.

The use of polynomial fields to determine the hyperstresses goes back
to \cite{SdB91}, where the hyperstress measures of every order are
constructed from the forces acting on the monomial fields (\ref{eq:monomials}),
and where it is shown that a consistent force system is determined
by its values on piecewise polynomial fields. Formula (\ref{eq:pointwise})
is a local form of this construction, in which the monomials are centered
at $x$ and the subbodies contract to $x$. Polynomial fields on contracting
domains were later used also for contact interactions and for powers.
In \cite[Thm.~5]{dIS97}, the linear field $((x-x_{0})\cdot\v n)U_{0}$,
on boxes that contract to the point $x_{0}$, isolates the double
force. In \cite{dIMS16}, the field $((x-\bar{x})\cdot\v n_{0})^{N-1}U_{0}$
on homothetic tetrahedra selects the contact interactions of the highest
order, and in \cite{BMM06,DMM06} the densities of powers that satisfy
integral bounds are obtained from their values on polynomial fields,
affine in \cite{BMM06} and of degree $k$ in \cite{DMM06}. Limits
on small cubes are used there in the proofs of estimates and of the
uniqueness of the densities. Here, no bound on the power other than
(C3) is assumed, and the formula gives the hyperstress of every order.

For $r=2$, the hyperstress is expressed by the double forces on three
orthogonal planes and the edge forces on their intersections in \cite{dIS95,dIS97},
by means of contracting tetrahedra, and in \cite{PGV10}, by means
of the principle of virtual powers for all subbodies. See also \cite{dIS11}.
Formula (\ref{eq:pointwise}) uses the total forces on small balls
instead, and it requires neither a description of the contact interactions
nor the regularity of the densities. Moments of arbitrary order of
a finite system of forces, obtained from the power expended on Taylor
polynomials, appear in \cite[Appendix~1]{GR64}. The relation between
moments of the loads and means of the stress in a finite body is classical
\cite[Sects.~220\textendash 221]{TT60}. In computational homogenization
\cite{KGB02,BSSF16,SKKH22} and in the mechanics of granular materials
\cite{CK05,God08,KC18}, analogous quotients on a finite volume define
macroscopic stresses of higher order, in \cite{God08} of arbitrary
order. To our knowledge, the pointwise limit (\ref{eq:pointwise}),
for an arbitrary consistent force system of order $r>1$, is new.

We now show that the conditions (C4) and (C5) can be verified on polynomial
fields, without uniformity in the field.
\begin{prop}
\label{prop:polynomial}Let $\{F_{\mathcal{P}}\}$ be a consistent
force system of order $r$.
\begin{enumerate}
\item[(i)] Condition (C4) holds if and only if, for every polynomial field $\v w$
of degree at most $r$,
\begin{equation}
F_{\mathcal{P}}(\v w)\to0\qquad\text{as }V(\mathcal{P})\to0,\label{eq:C4poly}
\end{equation}
 that is, for every $\eps>0$ there is $\gd>0$, which may depend
on $\v w$, such that $|F_{\mathcal{P}}(\v w)|\les\eps$ for every
subbody $\mathcal{P}$ with $V(\mathcal{P})<\gd$.
\item[(ii)] Condition (C5) holds if and only if, for every polynomial field $\v w$
of degree at most $r$, there is a constant $K_{\v w}$ such that
\begin{equation}
|F_{\mathcal{P}}(\v w)|\les K_{\v w}\,V(\mathcal{P})\qquad\text{for every subbody }\mathcal{P}.\label{eq:C5poly}
\end{equation}
\end{enumerate}
\end{prop}

\begin{proof}
The conditions are necessary, since $\norm{\v w}_{r,\mathcal{P}}\les\norm{\v w}_{r,\body}$.
We show that they are sufficient. For (i), the fields $\v w_{q\ga}$
of (\ref{eq:monomials}) are finitely many, and, given $\eps>0$,
(\ref{eq:C4poly}) gives a common $\gd$ such that $|F_{\mathcal{P}}(\v w_{q\ga})|\les\eps$
for all $q$ and $\ga$ whenever $V(\mathcal{P})<\gd$. The proof
of the sufficiency in Theorem~\ref{thm:ac} uses (C4) only in this
form, with $\eps$ in place of $M\eps$. Hence, the hyperstress measures
are absolutely continuous, and Theorem~\ref{thm:ac} gives (C4).

For (ii), the set functions $\mathcal{P}\mapsto F_{\mathcal{P}}(\v w_{q\ga})$
satisfy (S1), (S2) and, by (\ref{eq:C5poly}), (S4). By Theorem~\ref{thm:RN-set},
the measures $\nu_{q\ga}$ that extend them are absolutely continuous
with bounded densities. The relation (\ref{eq:recursion-measures})
and induction on $|\ga|$ show that the measures $\gs_{q\ga}$ have
bounded densities, and Theorem~\ref{thm:bounded} gives (C5).
\end{proof}
We now relate (C5) to the quasi-balance of power, which concerns the
contact interactions only. In \cite{DMM06}, a power is called weakly
balanced if, on velocity fields with compact support, it is bounded
by the integral of the velocity with respect to a measure. Such a
power is the sum of a body part and a contact part, and this decomposition
does not use a description of the contact interactions. For diffused
subbodies, a unique decomposition of this kind is given in \cite[Thm.~2.2]{DMM08}.
We use the decomposition with a multiple of the volume measure.
\begin{prop}
\label{prop:contactpart}Let $\{F_{\mathcal{P}}\}$ be a consistent
force system of order $r$. Assume that there is a number $c$ such
that
\begin{equation}
|F_{\body}(\v w)|\les c\int_{\body}|\v w|\dV\label{eq:weakbalance}
\end{equation}
for every $\v w\in C^{r}(\body,\rthree)$ with compact support in
the interior of $\body$.
\begin{enumerate}
\item[(i)] There is a unique $\v b\in\linf(\body,\rthree)$ such that, for every
subbody $\mathcal{P}$ and every $\v w\in C^{r}(\body,\rthree)$ with
compact support in the interior of $\mathcal{P}$,
\begin{equation}
F_{\mathcal{P}}(\v w)=\int_{\mathcal{P}}\v b\cdot\v w\dV.\label{eq:bodypart}
\end{equation}
Moreover, $|\v b|\les c$ almost everywhere.
\item[(ii)] The functionals
\begin{equation}
F_{\mathcal{P}}^{\mathrm{c}}(\v w)=F_{\mathcal{P}}(\v w)-\int_{\mathcal{P}}\v b\cdot\v w\dV\label{eq:contactpart}
\end{equation}
form a consistent force system of order $r$, the \emph{contact part}
of the force system, and $F_{\mathcal{P}}^{\mathrm{c}}(\v w)=0$ if
$\v w$ has compact support in the interior of $\mathcal{P}$.
\item[(iii)] Condition (C5) holds if and only if, for every $\v w\in C^{r}(\body,\rthree)$,
there is a constant $K_{\v w}$ such that
\begin{equation}
|F_{\mathcal{P}}^{\mathrm{c}}(\v w)|\les K_{\v w}V(\mathcal{P})\qquad\text{for every subbody }\mathcal{P}.\label{eq:qbcontact}
\end{equation}
It is sufficient that (\ref{eq:qbcontact}) holds for every polynomial
field of degree at most $r$.
\end{enumerate}
\end{prop}

\begin{proof}
For (i), let $\Lambda(\v w)=F_{\body}(\v w)$ for the fields with
compact support in the interior of $\body$. By (\ref{eq:weakbalance}),
$\Lambda$ is bounded with respect to the norm of $L^{1}(\body,\rthree)$,
in which these fields are dense. Hence, it extends to a bounded linear
functional on $L^{1}(\body,\rthree)$, and there is a unique $\v b\in\linf(\body,\rthree)$,
with $|\v b|\les c$ almost everywhere, that represents it. If the
support of $\v w$ is a compact subset of the interior of $\mathcal{P}$,
all the derivatives of $\v w$ vanish on $\body\setminus\mathcal{P}$,
and (\ref{eq:stressmeasures}) gives $F_{\mathcal{P}}(\v w)=F_{\body}(\v w)$,
which is (\ref{eq:bodypart}). The case $\mathcal{P}=\body$ gives
the uniqueness.

For (ii), the contact part is given by (\ref{eq:stressmeasures})
with the measures $\gs_{p0}$ replaced by $\gs_{p0}-b_{p}\dV$. By
Theorem~\ref{thm:stressmeasures}, it is consistent. The last statement
is (\ref{eq:bodypart}).

For (iii), we have
\begin{equation}
\big|F_{\mathcal{P}}(\v w)-F_{\mathcal{P}}^{\mathrm{c}}(\v w)\big|\les c\,\sup_{\body}|\v w|\,V(\mathcal{P})\label{eq:bodydiff}
\end{equation}
for every subbody and every field. If (C5) holds, then the bound (\ref{eq:C5poly})
holds for every field, with $K_{\v w}=K\norm{\v w}_{r,\body}$, and
(\ref{eq:bodydiff}) gives (\ref{eq:qbcontact}) for every field.
If (\ref{eq:qbcontact}) holds for the polynomial fields of degree
at most $r$, then, by (\ref{eq:bodydiff}), a bound of the form (\ref{eq:C5poly})
holds for these fields, and Proposition~\ref{prop:polynomial} gives
(C5).
\end{proof}
\begin{rem}
\label{rem:quasibalance}An inequality of the form (\ref{eq:C5poly}),
for every virtual velocity field and for the power of the contact
interactions, is the \emph{quasi-balance of power} of \cite{dIS97,dIMS16}.
By Proposition~\ref{prop:polynomial}, (C5) is equivalent to an inequality
of this form that is imposed on the total power and only for polynomial
velocity fields of degree at most $r$, without any additional assumption.
By Proposition~\ref{prop:contactpart}, for a consistent force system
that satisfies (\ref{eq:weakbalance}), (C5) is equivalent to the
quasi-balance of power for the contact part, although the latter does
not prescribe how the constant depends on the field. In \cite{dIS97},
the quasi-balance of the power of contact forces is motivated by the
volume-continuity of the stress power, of the power of inertial forces
and of the power of external body forces. The assumption (\ref{eq:weakbalance})
corresponds to the part of this hypothesis that concerns the body
forces and the inertial forces. The assumption (\ref{eq:weakbalance})
is needed, since it does not follow from (C5). For example, let $F_{\mathcal{P}}(\v w)=\int_{\mathcal{P}}\gs_{pi}w_{p,i}\dV$,
where $\gs$ is constant on each side of a plane that intersects the
interior of $\body$ and the traction on the plane has a jump. Then
(C5) holds, while the force on velocity fields with compact support
is concentrated on the plane.

Condition (C4) is strictly weaker than (C5). For example, let $x_{0}$
be an interior point of $\body$ and let $F_{\mathcal{P}}(\v w)=\int_{\mathcal{P}}|x-x_{0}|^{-1}w_{1}\dV$.
The density $|x-x_{0}|^{-1}$ is integrable and unbounded, so that
(C4) holds and (C5) does not.
\end{rem}

\section{An application to body forces and surface tractions}

\label{sec:classical}

As an application, we now consider force systems given in the classical
form (\ref{eq:classical}), as functionals on virtual velocities,
and determine when they are induced by stress fields. Since Cauchy's
argument uses small subbodies around every point, it is convenient
to let the subbodies vary in an open set $\mathcal{O}\subset\rthree$,
the interior of a body or $\rthree$ itself. A subbody in $\mathcal{O}$
is a body contained in $\mathcal{O}$. We denote by $S^{2}$ the unit
sphere.
\begin{assumption}
\label{ass:classical}The force system $\{F_{\mathcal{P}}\}$, indexed
by the subbodies $\mathcal{P}$ in $\mathcal{O}$, satisfies the following
conditions.
\begin{enumerate}
\item[(T1)] \emph{Body force.} There is a body force $\v b\in\linf(\mathcal{O},\rthree)$.
\item[(T2)] \emph{Cauchy's postulate.} There is a continuous traction field $\v t\from\mathcal{O}\times S^{2}\to\rthree$
such that
\begin{equation}
F_{\mathcal{P}}(\v w)=\int_{\mathcal{P}}\v b\cdot\v w\dV+\int_{\bdry\mathcal{P}}\v t(y,\v n(y))\cdot\v w(y)\dA(y)\label{eq:T2}
\end{equation}
for every subbody $\mathcal{P}$ in $\mathcal{O}$ and every $\v w\in C^{1}(\mathcal{O},\rthree)$.
\item[(T3)] \emph{Volume bound on the net surface force.} There is $K$ such
that
\begin{equation}
\Big|\int_{\bdry\mathcal{P}}\v t(y,\v n(y))\dA(y)\Big|\les K\,V(\mathcal{P})\label{eq:T3}
\end{equation}
for every subbody $\mathcal{P}$ in $\mathcal{O}$.
\end{enumerate}
\end{assumption}

We do not assume that the forces are balanced. In view of (T1), the
condition (T3) is equivalent to a volume bound on the resultant force
$F_{\mathcal{P}}(\v e_{p})\v e_{p}$, as in Remark~\ref{rem:resultant}.
Condition (T3) is the \emph{quasi-balance of contact forces} of \cite{NV90,dIS97}.
In the absence of edge forces, the theorems of Noll and Cauchy are
derived from it in \cite{dIS97}. See also the pseudobalance equations
of \cite{DP14}, where the density of the net contact force is obtained
by the Radon\textendash Nikodym theorem. Cauchy's construction uses
tetrahedra and thin boxes, which are not subbodies. The following
lemma extends (T3) to convex polyhedra.
\begin{lem}
\label{lem:polyhedra}Assume (T2) and (T3), and let $\Pi\subset\mathcal{O}$
be a compact convex polyhedron with nonempty interior, faces $\Pi_{k}$
and outward unit normals $\v n_{k}$. Then
\begin{equation}
\Big|\sum_{k}\int_{\Pi_{k}}\v t(y,\v n_{k})\dA(y)\Big|\les K\,V(\Pi).\label{eq:polyhedra}
\end{equation}
\end{lem}

\begin{proof}
We explain the idea here and give a complete proof in Appendix~\ref{app:polyhedra}.
The polyhedron $\Pi$ is not a subbody, since its boundary has edges
and vertices, and (T3) does not apply to it directly. We round off
the edges of $\Pi$ from inside. For $\eta>0$, let $G_{\eta}$ be
the set of points of the faces of $\Pi$ at distance at least $\eta$
from the edges. The rounding produces a smooth convex subbody $\mathcal{P}_{\eps}\subset\Pi$
whose boundary contains $G_{\eta}$, with the same outward normals
there, as illustrated in Figure~\ref{fig:rounding}. The remaining
parts of $\bdry\Pi$ and of $\bdry\mathcal{P}_{\eps}$ are the strips
of width $\eta$ along the edges and the rounded surfaces that replace
them, and their total area is at most a constant times $\eta$. Since
the traction is bounded on $\Pi\times S^{2}$, the net surface forces
on $\Pi$ and on $\mathcal{P}_{\eps}$ differ by at most a constant
times $\eta$. Applying (T3) to the subbody $\mathcal{P}_{\eps}$,
whose volume does not exceed $V(\Pi)$, and letting $\eta\to0$ gives
(\ref{eq:polyhedra}). For the approximation of convex bodies by smooth
convex bodies in general, see \cite[Sect.~3.4]{Sch14}.
\end{proof}
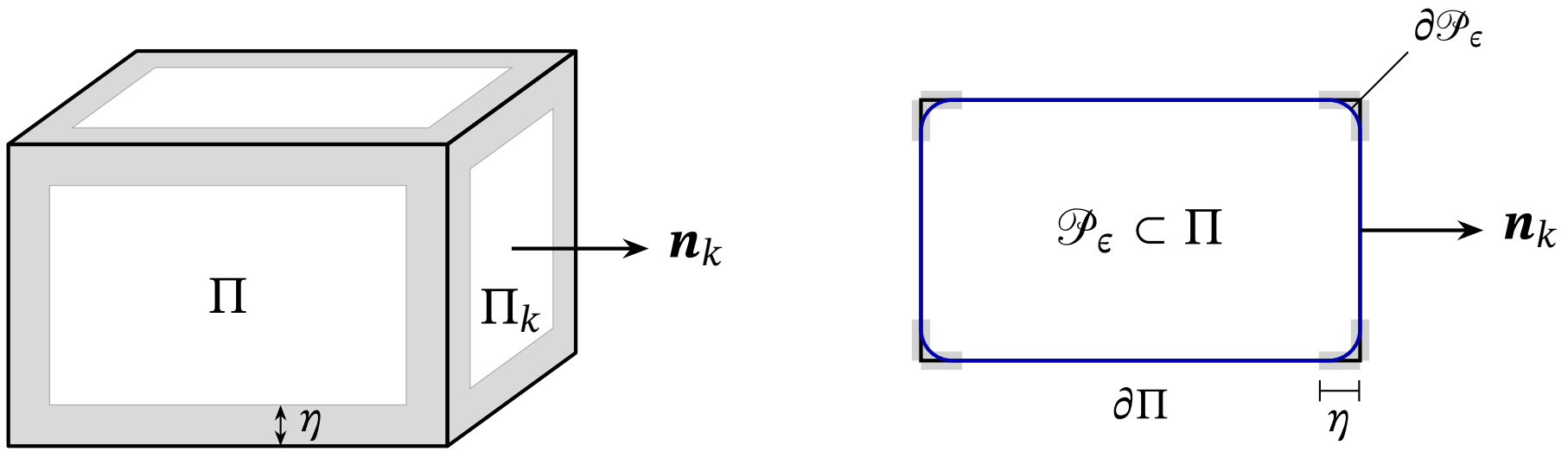
\begin{figure}
\begin{centering}
\begin{tikzpicture}[scale=1.05,baseline=(current bounding box.south)]
\fill[gray!30,even odd rule] (0.000,0.000) -- (3.200,0.000) -- (3.200,2.200) -- (0.000,2.200) -- cycle (0.300,0.300) -- (2.900,0.300) -- (2.900,1.900) -- (0.300,1.900) -- cycle;
\fill[gray!30,even odd rule] (0.000,2.200) -- (3.200,2.200) -- (4.135,2.880) -- (0.935,2.880) -- cycle (0.465,2.320) -- (3.065,2.320) -- (3.670,2.760) -- (1.070,2.760) -- cycle;
\fill[gray!30,even odd rule] (3.200,0.000) -- (3.200,2.200) -- (4.135,2.880) -- (4.135,0.680) -- cycle (3.365,0.420) -- (3.365,2.020) -- (3.970,2.460) -- (3.970,0.860) -- cycle;
\draw[thick,line join=round] (0.000,0.000) -- (3.200,0.000) -- (3.200,2.200) -- (0.000,2.200) -- cycle;
\draw[gray!70,very thin] (0.300,0.300) -- (2.900,0.300) -- (2.900,1.900) -- (0.300,1.900) -- cycle;
\draw[thick,line join=round] (0.000,2.200) -- (3.200,2.200) -- (4.135,2.880) -- (0.935,2.880) -- cycle;
\draw[gray!70,very thin] (0.465,2.320) -- (3.065,2.320) -- (3.670,2.760) -- (1.070,2.760) -- cycle;
\draw[thick,line join=round] (3.200,0.000) -- (3.200,2.200) -- (4.135,2.880) -- (4.135,0.680) -- cycle;
\draw[gray!70,very thin] (3.365,0.420) -- (3.365,2.020) -- (3.970,2.460) -- (3.970,0.860) -- cycle;
\draw[-{Stealth[length=2mm]},thick] (3.668,1.440) -- (4.668,1.440) node[right]{$\v n_{k}$};
\node at (3.668,0.990) {$\Pi_{k}$};
\node at (1.600,1.100) {$\Pi$};
\draw[{Stealth[length=1.2mm]}-{Stealth[length=1.2mm]},thin] (1.984,0.000) -- (1.984,0.300);
\node[right,font=\footnotesize] at (1.984,0.150) {$\eta$};
\end{tikzpicture}\hspace{1.2cm}
\begin{tikzpicture}[scale=1.05,baseline=(current bounding box.south)]
\draw[gray!35,line width=4pt] (0.000,0.000) -- (0.300,0.000);
\draw[gray!35,line width=4pt] (2.900,0.000) -- (3.200,0.000);
\draw[gray!35,line width=4pt] (3.200,0.000) -- (3.200,0.300);
\draw[gray!35,line width=4pt] (3.200,1.600) -- (3.200,1.900);
\draw[gray!35,line width=4pt] (3.200,1.900) -- (2.900,1.900);
\draw[gray!35,line width=4pt] (0.300,1.900) -- (0.000,1.900);
\draw[gray!35,line width=4pt] (0.000,1.900) -- (0.000,1.600);
\draw[gray!35,line width=4pt] (0.000,0.300) -- (0.000,0.000);
\draw[thick] (0,0) rectangle (3.200,1.900);
\draw[blue!70!black,thick,rounded corners=0.24cm] (0,0) rectangle (3.200,1.900);
\node at (1.600,0.950) {$\mathcal{P}_{\eps}\subset\Pi$};
\draw[-{Stealth[length=2mm]},thick] (3.200,0.950) -- (4.100,0.950) node[right]{$\v n_{k}$};
\draw[thin] (3.130,1.830) -- (3.550,2.250) node[above right,font=\footnotesize,inner sep=1pt]{$\bdry\mathcal{P}_{\eps}$};
\draw[|-|,thin] (2.900,-0.22) -- (3.200,-0.22) node[midway,below,font=\footnotesize]{$\eta$};
\node[below,font=\footnotesize] at (1.600,-0.05) {$\bdry\Pi$};
\end{tikzpicture}
\par\end{centering}
\caption{Rounding the edges of a convex polyhedron $\Pi$. On the left, the
shaded strips of width $\eta$ along the edges form $\protect\bdry\Pi\setminus G_{\eta}$.
On the right, in a section across the edges, the boundary of the smooth
convex subbody $\mathcal{P}_{\protect\eps}\subset\Pi$ (blue) coincides
with $\protect\bdry\Pi$, with the same normals, outside the strips.\protect\label{fig:rounding}}
\end{figure}

\begin{prop}
\label{prop:cauchy}Assume (T2) and (T3). Then there is a unique continuous
tensor field $\gs$ on $\mathcal{O}$ such that
\begin{equation}
\v t(x,\v n)=\gs(x)\v n,\qquad\text{i.e.,}\qquad t_{p}(x,\v n)=\gs_{pi}(x)n_{i},\label{eq:cauchy}
\end{equation}
for every $x\in\mathcal{O}$ and $\v n\in S^{2}$.
\end{prop}

\begin{proof}
This is Cauchy's argument \cite{TT60,GM76}, with the balance of forces
replaced by (\ref{eq:polyhedra}), as in \cite{dIS97}. See also \cite{DP14},
where a volume bound is used and the law of action and reaction is
assumed. Fix $x\in\mathcal{O}$.

\emph{Action and reaction.} We first show that $\v t(x,-\v n)=-\v t(x,\v n)$
for $\v n\in S^{2}$. Let $\Pi_{h}$ be the box centered at $x$ with
two square faces of side $\ell$ and normals $\pm\v n$ and height
$h$. Its volume is $\ell^{2}h$ and the area of its lateral faces
is $4\ell h$. By (\ref{eq:polyhedra}) and the boundedness of $\v t$,
as $h\to0$, we obtain
\[
\int_{Q_{\ell}}\big(\v t(y,\v n)+\v t(y,-\v n)\big)\dA(y)=0,
\]
where $Q_{\ell}$ is the square of side $\ell$ centered at $x$ in
the plane orthogonal to $\v n$. Dividing by $\ell^{2}$ and letting
$\ell\to0$, the continuity of $\v t$ gives $\v t(x,-\v n)=-\v t(x,\v n)$.

\begin{detailsbox}

\subsection*{Details on action and reaction}

Since $\mathcal{O}$ is open, there is $r_{0}>0$ such that the closed
ball $\ol B$ of radius $r_{0}$ about $x$ is contained in $\mathcal{O}$,
and the boxes used below lie in $\ol B$ for small $\ell$ and $h$.
Let $M$ be the maximum of $\abs{\v t}$ over the compact set $\ol B\times S^{2}$.
The faces of $\Pi_{h}$ are the top face $Q_{\ell}+\frac{h}{2}\v n$
with normal $\v n$, the bottom face $Q_{\ell}-\frac{h}{2}\v n$ with
normal $-\v n$, and four lateral faces of total area $4\ell h$.
Lemma~\ref{lem:polyhedra} gives
\[
\Big|\int_{Q_{\ell}}\big(\v t(y+\tfrac{h}{2}\v n,\v n)+\v t(y-\tfrac{h}{2}\v n,-\v n)\big)\dA(y)+\v L_{h}\Big|\les K\ell^{2}h,
\]
where $\v L_{h}$ is the contribution of the lateral faces, and $\abs{\v L_{h}}\les4M\ell h$.
As $h\to0$, the uniform continuity of $\v t$ on $\ol B\times S^{2}$
gives the uniform convergence of the integrand on $Q_{\ell}$ to $\v t(y,\v n)+\v t(y,-\v n)$,
while $\v L_{h}$ and the right-hand side tend to zero. This gives
the displayed identity for every small $\ell$. After division by
$\ell^{2}$, its left-hand side is the mean value over $Q_{\ell}$
of the continuous function $y\mapsto\v t(y,\v n)+\v t(y,-\v n)$,
which tends to the value of this function at $x$ as $\ell\to0$.

\end{detailsbox}

\emph{Linearity.} We now show that $\v t(x,\v n)$ is linear in $\v n$.
Let $\v n$ have nonzero components and let $s_{i}$ be the sign of
$n_{i}$. For small $h>0$, let $T_{h}$ be the tetrahedron with a
vertex at $x$, three faces in the planes through $x$ orthogonal
to $\v e_{i}$, with outward normals $-s_{i}\v e_{i}$, and a fourth
face with outward normal $\v n$ at distance $h$ from $x$. If $A_{h}$
is the area of the fourth face, the other faces have the areas $\abs{n_{i}}A_{h}$,
$A_{h}$ is proportional to $h^{2}$, and $V(T_{h})$ is proportional
to $h^{3}$. By (\ref{eq:polyhedra}) and the continuity of $\v t$,
\[
A_{h}\Big(\v t(x,\v n)+\sum_{i}\abs{n_{i}}\,\v t(x,-s_{i}\v e_{i})+o(1)\Big)=O(h^{3}).
\]
Dividing by $A_{h}$, letting $h\to0$, and using action and reaction,
we obtain $\v t(x,\v n)=\sum_{i}n_{i}\,\v t(x,\v e_{i})$. By the
continuity of $\v t$ in $\v n$, this holds for all $\v n\in S^{2}$.
Setting $\gs_{pi}(x)=t_{p}(x,\v e_{i})$ gives (\ref{eq:cauchy}),
and $\gs$ is continuous since $\v t$ is. Uniqueness is clear.
\end{proof}
\begin{detailsbox}

\subsection*{Details on linearity}

Explicitly,
\[
T_{h}=\{y\mid s_{i}(y_{i}-x_{i})\ges0,\ i=1,2,3,\ \v n\cdot(y-x)\les h\}.
\]
Since $s_{i}n_{i}=\abs{n_{i}}>0$, on the set defined by the first
three conditions $\v n\cdot(y-x)=\sum_{i}\abs{n_{i}}\abs{y_{i}-x_{i}}$,
and $T_{h}$ is the tetrahedron with the vertices $x$ and $x+(h/n_{i})\v e_{i}$.
In addition, $T_{h}=x+h(T_{1}-x)$, so that $A_{h}=h^{2}A_{1}$ and
$V(T_{h})=h^{3}V(T_{1})$. The face of $T_{h}$ in the plane $y_{i}=x_{i}$
is the orthogonal projection of the fourth face on this plane, and
the projection multiplies areas by $\abs{\v n\cdot\v e_{i}}=\abs{n_{i}}$.

For each face $F$ of $T_{h}$ with outward normal $\v n_{F}$,
\begin{multline*}
\Big|\int_{F}\v t(y,\v n_{F})\dA(y)-\mathcal{H}^{2}(F)\,\v t(x,\v n_{F})\Big|\\
\les\mathcal{H}^{2}(F)\sup_{y\in T_{h}}\abs{\v t(y,\v n_{F})-\v t(x,\v n_{F})},
\end{multline*}
and the supremum tends to zero as $h\to0$, by continuity, since $T_{h}$
shrinks to $x$. Summing over the four faces and using (\ref{eq:polyhedra}),
\[
A_{h}\Big|\v t(x,\v n)+\sum_{i}\abs{n_{i}}\,\v t(x,-s_{i}\v e_{i})\Big|\les K\,h^{3}V(T_{1})+o(A_{h}).
\]
Since $A_{h}=h^{2}A_{1}$, division by $A_{h}$ and the limit $h\to0$
give
\[
\v t(x,\v n)=-\sum_{i}\abs{n_{i}}\,\v t(x,-s_{i}\v e_{i}).
\]
By action and reaction, $\v t(x,-s_{i}\v e_{i})=-s_{i}\v t(x,\v e_{i})$,
and $\abs{n_{i}}s_{i}=n_{i}$. The unit vectors with nonzero components
are dense in $S^{2}$, and both sides of $\v t(x,\v n)=\sum_{i}n_{i}\v t(x,\v e_{i})$
are continuous in $\v n$, which extends the identity to all of $S^{2}$.
The components $\gs_{pi}(x)=t_{p}(x,\v e_{i})$ are continuous in
$x$, since $\v t$ is. If $\gs'$ is another field with $\v t(x,\v n)=\gs'(x)\v n$,
then $\gs'(x)\v e_{i}=\v t(x,\v e_{i})=\gs(x)\v e_{i}$ for each $i$,
and $\gs'=\gs$.

\end{detailsbox}

The next step identifies the divergence of $\gs$ as a Radon\textendash Nikodym
derivative. Here, $\diver\gs$ is the distributional divergence, $(\diver\gs)_{p}=\gs_{pi,i}$.
Thus, for a test function $\vph\in C_{c}^{\infty}(\mathcal{O})$,
$\langle\diver\gs,\vph\rangle$ is the vector with the components
\begin{equation}
\langle(\diver\gs)_{p},\vph\rangle=-\int_{\mathcal{O}}\gs_{pi}\vph_{,i}\dV.\label{eq:distdiv}
\end{equation}

\begin{prop}
\label{prop:divergence}Let $\gs$ be a continuous tensor field on
$\mathcal{O}$ such that
\begin{equation}
\Big|\int_{\bdry\mathcal{P}}\gs\v n\dA\Big|\les K\,V(\mathcal{P})\label{eq:sigmabound}
\end{equation}
for every subbody $\mathcal{P}$ in $\mathcal{O}$. Then $\diver\gs\in\linf(\mathcal{O},\rthree)$
with $\abs{\diver\gs}\les K$ almost everywhere, and, for every subbody
$\mathcal{P}$ in $\mathcal{O}$ and every $\v w\in C^{1}(\mathcal{O},\rthree)$,
\begin{equation}
\int_{\bdry\mathcal{P}}(\gs\v n)\cdot\v w\dA=\int_{\mathcal{P}}\big((\diver\gs)\cdot\v w+\gs_{pi}w_{p,i}\big)\dV.\label{eq:gaussgreen}
\end{equation}
In particular, the net surface force $\mathcal{P}\mapsto\int_{\bdry\mathcal{P}}\gs\v n\dA$
is the restriction to subbodies of the measure with Radon\textendash Nikodym
derivative $\diver\gs$. Conversely, if $\gs$ is continuous and $\diver\gs\in\linf(\mathcal{O},\rthree)$,
then (\ref{eq:gaussgreen}) holds, and (\ref{eq:sigmabound}) holds
with $K=\norm{\diver\gs}_{\linf}$.
\end{prop}

\begin{proof}
\emph{The divergence is bounded.} We first show that $\diver\gs\in\linf(\mathcal{O},\rthree)$
and $\abs{\diver\gs}\les K$ almost everywhere. By Lemma~\ref{lem:polyhedra},
applied to the traction $\gs\v n$, (\ref{eq:sigmabound}) holds for
cubes. Let $\vph\in C_{c}^{\infty}(\mathcal{O})$ and $h>0$ small,
and consider the cubes $Q_{a}=x_{a}+[-h/2,h/2]^{3}$ of side $h$,
centered at the points $x_{a}=ha$, $a\in\mathbb{Z}^{3}$. For small
$h$, every cube that meets the support of $\vph$, and its neighbors,
are contained in $\mathcal{O}$, and only these cubes contribute below.
Summing over the cubes and rearranging the sum over the common faces
of adjacent cubes, we have
\[
\sum_{a}\vph(x_{a})\int_{\bdry Q_{a}}\gs\v n\dA=\sum_{a,i}\big(\vph(x_{a})-\vph(x_{a}+h\v e_{i})\big)\int_{F_{a,i}}\gs\v e_{i}\dA,
\]
 where $F_{a,i}$ is the face of $Q_{a}$ with outward normal $\v e_{i}$.
As $h\to0$, the continuity of $\gs$ and the smoothness of $\vph$
show that the right-hand side tends to
\[
-\int_{\mathcal{O}}\gs_{pi}\vph_{,i}\dV\,\v e_{p}=\langle\diver\gs,\vph\rangle.
\]
 The left-hand side is bounded by $K\sum_{a}\abs{\vph(x_{a})}h^{3}\to K\norm{\vph}_{\lp 1}$.
Hence, $\abs{\langle\diver\gs,\vph\rangle}\les K\norm{\vph}_{\lp 1}$,
and by the duality of $\lp 1$ and $\linf$, $\diver\gs\in\linf$.
The bound $\abs{\diver\gs}\les K$ follows by applying this to the
components $\v e\cdot\diver\gs$, as in the proof of Theorem~\ref{thm:RN-set}.

\begin{detailsbox}

\subsection*{Details on the summation over cubes}

Only finitely many terms are nonzero, since $\vph(x_{a})=0$ unless
$Q_{a}$ meets the support of $\vph$. Two adjacent cubes $Q_{a}$
and $Q_{a+i}=Q_{a}+h\v e_{i}$, where $a+i$ is the lattice point
$a$ shifted by $1$ in the $i$th coordinate, share the face $F_{a,i}$,
which is the face of $Q_{a+i}$ with outward normal $-\v e_{i}$.
In the sum $\sum_{a}\vph(x_{a})\int_{\bdry Q_{a}}\gs\v n\dA$, the
face $F_{a,i}$ appears twice, with the term $\vph(x_{a})\int_{F_{a,i}}\gs\v e_{i}\dA$
from $Q_{a}$ and the term $-\vph(x_{a}+h\v e_{i})\int_{F_{a,i}}\gs\v e_{i}\dA$
from $Q_{a+i}$. Collecting the two terms for every face gives the
right-hand side.

For the limit, Taylor's theorem gives $\vph(x_{a})-\vph(x_{a}+h\v e_{i})=-h\vph_{,i}(x_{a})+O(h^{2})$
uniformly in $a$. The field $\gs$ is uniformly continuous on a compact
neighborhood of the support of $\vph$ in $\mathcal{O}$, and $\int_{F_{a,i}}\gs\v e_{i}\dA=h^{2}\big(\gs(x_{a})\v e_{i}+o(1)\big)$
uniformly in $a$. The number of cubes involved is of order $h^{-3}$.
Hence, the right-hand side is
\[
-\sum_{a}h^{3}\vph_{,i}(x_{a})\,\gs_{pi}(x_{a})\,\v e_{p}+o(1),
\]
 a Riemann sum that converges to $-\int_{\mathcal{O}}\gs_{pi}\vph_{,i}\dV\,\v e_{p}$,
which is $\langle\diver\gs,\vph\rangle$ by (\ref{eq:distdiv}). On
the left-hand side, Lemma~\ref{lem:polyhedra} applies to the continuous
traction $\v t(y,\v n)=\gs(y)\v n$, which satisfies (T3) by (\ref{eq:sigmabound}),
and gives $\abs{\int_{\bdry Q_{a}}\gs\v n\dA}\les Kh^{3}$. The sum
$\sum_{a}\abs{\vph(x_{a})}h^{3}$ is a Riemann sum of $\int_{\mathcal{O}}\abs{\vph}\dV$.

\end{detailsbox}

\begin{detailsbox}

\subsection*{Details on the bound on the divergence}

For each $p$, the linear functional $\vph\mapsto\langle(\diver\gs)_{p},\vph\rangle$
on $C_{c}^{\infty}(\mathcal{O})$ is bounded by $K\norm{\vph}_{\lp 1}$.
Since $C_{c}^{\infty}(\mathcal{O})$ is dense in $\lp 1(\mathcal{O})$,
it extends to a bounded linear functional on $\lp 1(\mathcal{O})$.
By the duality of $\lp 1$ and $\linf$, it is represented by a function
$g_{p}\in\linf(\mathcal{O})$ with $\norm{g_{p}}_{\linf}\les K$,
so that $\langle(\diver\gs)_{p},\vph\rangle=\int_{\mathcal{O}}g_{p}\vph\dV$
for every test function, and $\diver\gs=\v g$ as distributions. For
a unit vector $\v e$, the same argument applied to $\v e\cdot\gs\v n$,
with $\abs{\v e\cdot\int_{\bdry Q_{a}}\gs\v n\dA}\les Kh^{3}$, gives
$\abs{\int_{\mathcal{O}}(\v e\cdot\v g)\vph\dV}\les K\norm{\vph}_{\lp 1}$,
and hence $\abs{\v e\cdot\v g}\les K$ almost everywhere. Taking $\v e$
in a countable dense subset of the unit sphere, as in the details
of Theorem~\ref{thm:RN-set}, gives $\abs{\v g}\les K$ almost everywhere.

\end{detailsbox}

\emph{Gauss\textendash Green.} We now show that (\ref{eq:gaussgreen})
holds whenever $\gs$ is continuous and $\diver\gs\in\linf(\mathcal{O},\rthree)$.
This gives the second assertion of the proposition and, below, its
converse part. Let $\v v$ be the vector field $v_{i}=\gs_{pi}w_{p}$.
It is continuous, and its distributional divergence is
\[
\diver\v v=(\diver\gs)\cdot\v w+\gs_{pi}w_{p,i}\in\linf_{\mathrm{loc}}(\mathcal{O}),
\]
which follows by approximating $w_{p}\vph$ in $C^{1}$ by smooth
functions. Let $\v v_{\eps}$ be the mollification of $\v v$. On
the compact set $\mathcal{P}\subset\mathcal{O}$, for small $\eps$,
$\v v_{\eps}\to\v v$ uniformly and $\diver\v v_{\eps}=(\diver\v v)_{\eps}\to\diver\v v$
in $\lp 1(\mathcal{P})$. The divergence theorem for $\v v_{\eps}$
on $\mathcal{P}$ gives (\ref{eq:gaussgreen}) in the limit. For $\v w=\v e_{p}$,
(\ref{eq:gaussgreen}) shows that the net surface force is $\int_{\mathcal{P}}\diver\gs\dV$,
and the converse statement follows.
\end{proof}
\begin{detailsbox}

\subsection*{Details on the Gauss\textendash Green formula}

\emph{The product rule.} For $\vph\in C_{c}^{\infty}(\mathcal{O})$,
\[
\langle\diver\v v,\vph\rangle=-\int_{\mathcal{O}}\gs_{pi}w_{p}\vph_{,i}\dV=-\int_{\mathcal{O}}\gs_{pi}(w_{p}\vph)_{,i}\dV+\int_{\mathcal{O}}\gs_{pi}w_{p,i}\vph\dV.
\]
The function $\psi_{p}=w_{p}\vph$ is of class $C^{1}$ with compact
support. The identity $-\int_{\mathcal{O}}\gs_{pi}\psi_{,i}\dV=\int_{\mathcal{O}}(\diver\gs)_{p}\psi\dV$
holds for smooth $\psi$ with compact support by the definition of
the distributional divergence. It extends to $\psi$ of class $C^{1}$
with compact support, since the mollifications $\psi_{\eps}$ converge
to $\psi$ in $C^{1}$ with supports in a fixed compact set, and both
sides are continuous with respect to this convergence. Hence,
\[
\langle\diver\v v,\vph\rangle=\int_{\mathcal{O}}\big((\diver\gs)\cdot\v w+\gs_{pi}w_{p,i}\big)\vph\dV,
\]
which is the stated formula for $\diver\v v$.

\emph{The mollification.} Let $\gd_{0}>0$ be smaller than the distance
from $\mathcal{P}$ to the complement of $\mathcal{O}$, and let $\ol N$
be the closed $\gd_{0}$-neighborhood of $\mathcal{P}$, a compact
subset of $\mathcal{O}$. For $\eps<\gd_{0}/2$, the mollification
$\v v_{\eps}$ is smooth on the $\gd_{0}/2$-neighborhood of $\mathcal{P}$,
and the uniform continuity of $\v v$ on $\ol N$ gives $\v v_{\eps}\to\v v$
uniformly on $\mathcal{P}$. Distributional derivatives commute with
mollification, $\diver\v v_{\eps}=(\diver\v v)_{\eps}$, and the mollifications
of the locally integrable function $\diver\v v$ converge to it in
$\lp 1(\mathcal{P})$. The classical divergence theorem for the smooth
field $\v v_{\eps}$ gives
\[
\int_{\bdry\mathcal{P}}\v v_{\eps}\cdot\v n\dA=\int_{\mathcal{P}}\diver\v v_{\eps}\dV.
\]
On $\bdry\mathcal{P}$, which has finite area, $\v v_{\eps}\cdot\v n\to\v v\cdot\v n$
uniformly. Passing to the limit gives $\int_{\bdry\mathcal{P}}\v v\cdot\v n\dA=\int_{\mathcal{P}}\diver\v v\dV$,
which is (\ref{eq:gaussgreen}), since $\v v\cdot\v n=\gs_{pi}w_{p}n_{i}=(\gs\v n)\cdot\v w$.

\emph{The converse.} The product rule and the mollification argument
use only the continuity of $\gs$ and the boundedness of $\diver\gs$,
and they give (\ref{eq:gaussgreen}) under the assumptions of the
converse. For $\v w=\v e_{p}$, (\ref{eq:gaussgreen}) gives $\int_{\bdry\mathcal{P}}\gs\v n\dA=\int_{\mathcal{P}}\diver\gs\dV$,
and
\[
\Big|\int_{\bdry\mathcal{P}}\gs\v n\dA\Big|\les\norm{\diver\gs}_{\linf}V(\mathcal{P}).
\]

\end{detailsbox}

We can now state the characterization of the force systems of the
classical form that are induced by stresses. The representation (\ref{eq:rsigma})
below is a formulation of the classical principle of virtual work,
or virtual power, without the balance of forces. The virtual power
of the forces acting on a subbody, which in the classical form is
the power of the body force and of the tractions, is expressed as
the power of the self-force density on the velocity field and of the
stress on the velocity gradient. For balanced forces, $\v r=0$, and
(\ref{eq:rsigma}) is the classical principle of virtual power stating
that the external power equals the internal power of the stress.
\begin{thm}
\label{thm:classical}Let $\{F_{\mathcal{P}}\}$ be a force system
of order $1$ indexed by the subbodies in $\mathcal{O}$. The following
conditions are equivalent.
\begin{enumerate}
\item[(i)] The force system satisfies (T1)\textendash (T3).
\item[(ii)] There are a self-force density $\v r\in\linf(\mathcal{O},\rthree)$
and a continuous stress field $\gs$ on $\mathcal{O}$ with $\diver\gs\in\linf(\mathcal{O},\rthree)$
such that
\begin{equation}
F_{\mathcal{P}}(\v w)=\int_{\mathcal{P}}\big(\v r\cdot\v w+\gs_{pi}w_{p,i}\big)\dV\label{eq:rsigma}
\end{equation}
for every subbody $\mathcal{P}$ in $\mathcal{O}$ and every $\v w\in C^{1}(\mathcal{O},\rthree)$.
\end{enumerate}
In this case, $\v r$ and $\gs$ are unique, and
\begin{equation}
\v b=\v r-\diver\gs,\qquad\v t(x,\v n)=\gs(x)\v n.\label{eq:b-t}
\end{equation}
Moreover, for every body $\body\subset\mathcal{O}$, the restriction
of the force system to the subbodies of $\body$ is consistent and
satisfies (C5), its stress measures are $\v r\dV$ and $\gs\dV$,
and $\v r$ and $\gs$ are given almost everywhere by (\ref{eq:pointwise1}).
Since $\gs$ is continuous, the formula for $\gs$ holds at every
point of $\mathcal{O}$.
\end{thm}

\begin{proof}
We first show that (i) implies (ii). Assume (i). By Proposition~\ref{prop:cauchy},
$\v t(x,\v n)=\gs(x)\v n$ with $\gs$ continuous, and (T3) is (\ref{eq:sigmabound}).
By Proposition~\ref{prop:divergence}, $\diver\gs\in\linf$, and
substituting (\ref{eq:gaussgreen}) in (\ref{eq:T2}) gives (\ref{eq:rsigma})
with $\v r=\v b+\diver\gs\in\linf$.

We now show that (ii) implies (i). Assume (ii). By Proposition~\ref{prop:divergence},
(\ref{eq:gaussgreen}) holds, and (\ref{eq:rsigma}) takes the form
(\ref{eq:T2}) with $\v b$ and $\v t$ given by (\ref{eq:b-t}).
The traction is continuous, $\v b$ is bounded, and (T3) is the converse
part of Proposition~\ref{prop:divergence}.

Finally, we show the remaining statements. On a body $\body\subset\mathcal{O}$,
the fields $\v r$ and $\gs$ are bounded, and (\ref{eq:rsigma})
is a representation of the form (\ref{eq:stressmeasures}) with the
measures $\v r\dV$ and $\gs\dV$. By Theorem~\ref{thm:stressmeasures}
the restricted force system is consistent and these are its unique
stress measures, and Theorem~\ref{thm:bounded} gives (C5). Uniqueness
of $\v r$ and $\gs$ almost everywhere follows, and, $\gs$ being
continuous, it is unique everywhere. Finally, Theorem~\ref{thm:pointwise}
gives (\ref{eq:pointwise1}). For the last statement, (\ref{eq:rsigma})
gives
\[
F_{B_{\rho}(x)}\big((y_{i}-x_{i})\v e_{p}\big)=\int_{B_{\rho}(x)}(y_{i}-x_{i})r_{p}\dV+\int_{B_{\rho}(x)}\gs_{pi}\dV.
\]
Divided by $V(B_{\rho}(x))$, the first term is bounded by $\rho\norm{\v r}_{\linf}$,
and the second term tends to $\gs_{pi}(x)$ at every $x\in\mathcal{O}$
since $\gs$ is continuous.
\end{proof}
\begin{detailsbox}

\subsection*{Details on the two implications}

\emph{From (i) to (ii).} By (\ref{eq:T2}) and (\ref{eq:cauchy}),
\[
F_{\mathcal{P}}(\v w)=\int_{\mathcal{P}}\v b\cdot\v w\dV+\int_{\bdry\mathcal{P}}(\gs\v n)\cdot\v w\dA.
\]
By (\ref{eq:gaussgreen}), the surface integral equals $\int_{\mathcal{P}}\big((\diver\gs)\cdot\v w+\gs_{pi}w_{p,i}\big)\dV$,
and
\[
F_{\mathcal{P}}(\v w)=\int_{\mathcal{P}}\big((\v b+\diver\gs)\cdot\v w+\gs_{pi}w_{p,i}\big)\dV.
\]
This is (\ref{eq:rsigma}) with $\v r=\v b+\diver\gs$, which is bounded
as the sum of two bounded fields.

\emph{From (ii) to (i).} By (\ref{eq:gaussgreen}),
\[
\int_{\mathcal{P}}\gs_{pi}w_{p,i}\dV=\int_{\bdry\mathcal{P}}(\gs\v n)\cdot\v w\dA-\int_{\mathcal{P}}(\diver\gs)\cdot\v w\dV.
\]
Substituting in (\ref{eq:rsigma}) gives (\ref{eq:T2}) with $\v b=\v r-\diver\gs\in\linf$
and $\v t(x,\v n)=\gs(x)\v n$, which is continuous on $\mathcal{O}\times S^{2}$
because $\gs$ is continuous. Condition (T3) is (\ref{eq:sigmabound})
with $K=\norm{\diver\gs}_{\linf}$.

\end{detailsbox}

\begin{detailsbox}

\subsection*{Details on the restriction to a body and on uniqueness}

Let $\body\subset\mathcal{O}$ be a body. The field $\v r$ is bounded,
and $\gs$ is bounded on $\body$, being continuous on a compact set.
The measures $A\mapsto\int_{A}\v r\dV$ and $A\mapsto\int_{A}\gs\dV$
are therefore bounded Borel measures on $\body$, and (\ref{eq:rsigma})
is the representation (\ref{eq:stressmeasures}) for $r=1$, with
$\dee{\gs_{p0}}=r_{p}\dV$ and $\dee{\gs_{pi}}=\gs_{pi}\dV$, where,
on the left, $\gs_{pi}$ denotes the stress measure for the multi-index
$\ga=i$. By Theorem~\ref{thm:stressmeasures}, the restricted force
system is consistent, and these are its unique stress measures. Their
densities are bounded, and Theorem~\ref{thm:bounded} gives (C5).

If $(\v r',\gs')$ is another pair as in (ii), the same applies to
it, and the uniqueness of the stress measures gives $\v r=\v r'$
and $\gs=\gs'$ almost everywhere on $\body$. The open set $\mathcal{O}$
is the union of countably many closed balls contained in it, for example
the balls with rational centers and radii, and closed balls are bodies.
Hence, $\v r=\v r'$ and $\gs=\gs'$ almost everywhere on $\mathcal{O}$.
The set where the continuous fields $\gs$ and $\gs'$ differ is open
and has volume zero. It is therefore empty, and $\gs=\gs'$ everywhere.
Finally, for almost every $x\in\mathcal{O}$, Theorem~\ref{thm:pointwise},
applied on a closed ball about $x$ contained in $\mathcal{O}$, gives
(\ref{eq:pointwise1}).

\end{detailsbox}
\begin{rem}
\label{rem:balance}If the forces are balanced on every subbody, then
$\v r=0$ by Remark~\ref{rem:order1}, and (\ref{eq:b-t}) is the
classical relation $\v b=-\diver\gs$. If, in addition, the virtual
power of rigid rotations vanishes on every subbody, $\gs$ is symmetric.
Without balance, the self-force density $\v r$ is the Radon\textendash Nikodym
derivative of the resultant force (Remark~\ref{rem:resultant}),
and the stress acts on the velocity gradient. The pair $(\v r,\gs)$
is the variational stress of \cite[Sect.~10.7 and pp.~249\textendash 250]{Seg23}
in $\rthree$, as in \cite{GMS26a,GMS26b}.
\end{rem}

\begin{rem}
\label{rem:comparison}The assumptions (T1)\textendash (T3) differ
from those of \cite{Nol59,GW67} in two respects. The balance of forces
is replaced by the volume bound (T3) on the net surface force, and
no area bound is needed, since the traction is assumed continuous.
The best possible constant in (T3) is $\norm{\diver\gs}_{\linf}$.
Weakening the continuity of $\v t$ in $x$ leads to stresses with
divergence in $\lp p$ or with a measure divergence, as in \cite{Sil91,DMM99},
where Cauchy's theorem is proved under integrability assumptions.
Here, we keep the traction continuous, which makes the role of the
Radon\textendash Nikodym theorem transparent.
\end{rem}

\begin{rem}
\label{rem:contactpower}For tractions that obey the Cauchy postulate,
the quasi-balance of contact forces and the quasi-balance of power
are equivalent on every body contained in $\mathcal{O}$. Let (T2)
and (T3) hold, and let $\body\subset\mathcal{O}$ be a body. By Propositions~\ref{prop:cauchy}
and~\ref{prop:divergence}, (\ref{eq:gaussgreen}) gives, for every
subbody $\mathcal{P}$ of $\body$ and every $\v w\in C^{1}(\mathcal{O},\rthree)$,
\begin{equation}
\Big|\int_{\bdry\mathcal{P}}\v t(y,\v n(y))\cdot\v w(y)\dA(y)\Big|\les K_{\v w}\,V(\mathcal{P}),\label{eq:contactpower}
\end{equation}

\begin{equation}
K_{\v w}=\sup_{\body}\big|\gs_{pi}w_{p,i}\big|+\norm{\diver\gs}_{\linf}\sup_{\body}|\v w|.\label{eq:Kw}
\end{equation}
 Conversely, (\ref{eq:contactpower}) for the constant fields $\v e_{p}$
gives a bound of the form (\ref{eq:T3}) for the subbodies of $\body$.
This equivalence is a property of the first order. In \cite{dIMS16}
it is observed that, for rigid velocity fields, the quasi-balance
of power reduces to the quasi-balance of forces, and that the latter
is not sufficient for stress states of order two or higher.
\end{rem}

\section{Two examples}

\label{sec:examples}

\textbf{A membrane.} Let $\Sigma=\{x_{3}=0\}$ and let $S_{pa}$,
$p=1,2,3$, $a=1,2$, be smooth functions on $\Sigma$, representing
the stress of a membrane. Define a force system of order $1$ on a
body $\body$ by
\begin{equation}
F_{\mathcal{P}}(\v w)=\int_{\mathcal{P}\cap\Sigma}S_{pa}w_{p,a}\dA.\label{eq:membrane}
\end{equation}
This is the representation (\ref{eq:stressmeasures}) with $\v r=0$,
$\gs_{pa}=S_{pa}\,\mathcal{H}^{2}\llcorner\Sigma$ and $\gs_{p3}=0$,
where $\mathcal{H}^{2}\llcorner\Sigma$ is the area measure of $\Sigma$.
By Theorem~\ref{thm:stressmeasures}, the force system is consistent.
The stress measures are singular with respect to $\mathcal{L}^{3}$,
(C4) fails unless $S_{pa}=0$ almost everywhere on $\Sigma\cap\body$,
and the limits (\ref{eq:pointwise1}) vanish almost everywhere, in
accordance with Theorem~\ref{thm:pointwise}. If $\bdry\mathcal{P}$
intersects $\Sigma$ transversally, then $\mathcal{P}\cap\Sigma$
is a planar region with a smooth boundary curve $\bdry\mathcal{P}\cap\Sigma$,
with outward unit normal $\v m$ in $\Sigma$, and the divergence
theorem in $\Sigma$ gives
\begin{equation}
F_{\mathcal{P}}(\v w)=-\int_{\mathcal{P}\cap\Sigma}S_{pa,a}w_{p}\dA+\int_{\bdry\mathcal{P}\cap\Sigma}S_{pa}m_{a}w_{p}\,\dee l.\label{eq:edge}
\end{equation}
The first term is a body force concentrated on $\Sigma$, and the
second is a force distributed along a curve on $\bdry\mathcal{P}$,
an edge interaction in the sense of \cite{NV90}. For edge interactions
in second-gradient continua and their representation by a hyperstress,
see \cite{dIS95,dIS97}. Neither is of the form (\ref{eq:T2}), although
the force system is induced by a stress.

\textbf{A second-grade material.} Let $r=2$ and let $\v r$, $\gs_{pi}$
and $H_{pij}=H_{pji}$ be smooth fields on $\body$, and define
\begin{equation}
F_{\mathcal{P}}(\v w)=\int_{\mathcal{P}}\big(r_{p}w_{p}+\gs_{pi}w_{p,i}+H_{pij}w_{p,ij}\big)\dV.\label{eq:secondgrade}
\end{equation}
The hyperstress measures have the densities $r_{p}$, $\gs_{pi}$
and $H_{pij}$ (with the obvious identification of the multi-indices),
and the force system is consistent and satisfies (C5). Integrating
by parts twice,
\begin{multline}
F_{\mathcal{P}}(\v w)=\int_{\mathcal{P}}\big(r_{p}-\gs_{pi,i}+H_{pij,ij}\big)w_{p}\dV\\
+\int_{\bdry\mathcal{P}}\big(\gs_{pi}-H_{pij,j}\big)n_{i}w_{p}\dA+\int_{\bdry\mathcal{P}}H_{pij}n_{j}w_{p,i}\dA.\label{eq:secondgrade-bdry}
\end{multline}
The last term acts on the gradient of $\v w$ on $\bdry\mathcal{P}$.
Decomposing the gradient into its normal derivative and its tangential
part, and integrating the tangential part by parts on the closed surface
$\bdry\mathcal{P}$, one obtains a traction that depends on the curvature
of $\bdry\mathcal{P}$, and a double force $H_{pij}n_{i}n_{j}$ acting
on the normal derivative of $w_{p}$. Thus, unless $H_{pij}=0$, the
Cauchy postulate (T2) fails, while Theorems~\ref{thm:stressmeasures},
\ref{thm:ac}, \ref{thm:bounded} and \ref{thm:pointwise} apply as
they stand. In particular, by (\ref{eq:pointwise}), the second-order
part of the hyperstress is obtained from the forces on small balls
for quadratic velocity fields,
\[
H_{pij}(x)=\half\lim_{\rho\to0}\frac{F_{B_{\rho}(x)}\big((y_{i}-x_{i})(y_{j}-x_{j})\v e_{p}\big)}{V(B_{\rho}(x))}
\]
for every interior point $x$, with no summation over $i,j$ on the
right. The factor $\half$ appears both for $i\neq j$, where the
multi-index $\ga=i+j$ collects $H_{pij}+H_{pji}$, and for $i=j$,
where $\ga!=2$.

We write the traction and the double force explicitly. Let $\diver\nolimits_{\bdry\mathcal{P}}$
be the surface divergence on $\bdry\mathcal{P}$, let $\kappa=\diver\nolimits_{\bdry\mathcal{P}}\v n$
be the sum of the principal curvatures, positive for a ball, and,
for each $p$, let $\v h_{p}$ be the vector field on $\bdry\mathcal{P}$
with the components $H_{pij}n_{j}$, $i=1,2,3$. Its tangential part
is $\v h_{p}-(\v h_{p}\cdot\v n)\v n$, and $\diver\nolimits_{\bdry\mathcal{P}}\big((\v h_{p}\cdot\v n)\v n\big)=\kappa\,\v h_{p}\cdot\v n$.
Since $\bdry\mathcal{P}$ is a closed surface, the divergence theorem
on $\bdry\mathcal{P}$ transforms the last integral in (\ref{eq:secondgrade-bdry}),
and the power of the contact interactions is
\begin{equation}
\int_{\bdry\mathcal{P}}\Big(t_{p}w_{p}+H_{pij}n_{i}n_{j}\,\frac{\partial w_{p}}{\partial n}\Big)\dA,\label{eq:contact2}
\end{equation}

\begin{equation}
t_{p}=\big(\gs_{pi}-H_{pij,j}\big)n_{i}-\diver\nolimits_{\bdry\mathcal{P}}\v h_{p}+\kappa\,H_{pij}n_{i}n_{j}.\label{eq:traction2}
\end{equation}
For a scalar velocity field, this is formula (14) of \cite{DMM06},
which is written there without the surface divergence. Hence, the
traction depends on the normal, on the curvature tensor of$\bdry\mathcal{P}$,
through $\diver\nolimits_{\bdry\mathcal{P}}\v h_{p}$ and $\kappa$,
and on the first derivatives of the hyperstress. By (C5), the forces
are nevertheless bounded by the volume.

The dependence of the traction on the curvature of the boundary, and
the edge and wedge interactions that arise when the boundary is not
smooth, are studied in \cite{dIS97,dISM12,dIMS16}. As shown in \cite{RdI26},
this dependence does not contradict Noll's theorem, whose hypotheses
exclude edge and wedge interactions and require a uniformly bounded
surface density. Recent applications of second-gradient continua concern
viscous fluids \cite{BR26}, where the traction on each part contains
the surface divergence of the hyperstress applied to the normal, and
the mean curvature of the boundary, as in (\ref{eq:traction2}), elasticity
in Lagrangian and Eulerian form \cite{dIEFS22,FS25}, and plates,
with conditions at edges and corners \cite{MS25}. A third-gradient
model, which corresponds to $r=3$ in one dimension, is derived from
a periodic microstructure in \cite{ADRS27}. For bodies with edges,
a representation of second-order contact powers that includes the
edge forces is given in \cite[Thm.~7]{DMM06}.

\section{Concluding remarks}

\label{sec:concl}

The results may be summarized as a hierarchy of conditions on a force
system. Additivity, continuity and boundedness are equivalent to the
representation by unique hyperstress measures. Uniform absolute continuity
is equivalent to the existence of hyperstress fields, the Radon\textendash Nikodym
derivatives of the hyperstress measures, and a volume bound is equivalent
to bounded hyperstress fields. The volume bound can be verified on
polynomial velocity fields, and it is equivalent to an inequality
of the form of the quasi-balance of power \cite{dIS97,dIMS16}, imposed
on the total power and only for these fields. If the forces act on
velocity fields with compact support as a bounded body force, the
volume bound is also equivalent to the quasi-balance of power for
the contact part. In all cases, and for every order $r$, the forces
on small balls determine the hyperstress fields by (\ref{eq:pointwise}).
This is the central result of the note. The formula uses neither equilibrium
nor a description of the contact interactions, and it separates the
hyperstresses of the different orders. The classical form, with body
forces and a continuous traction obeying the Cauchy postulate, is
a further restriction. It holds exactly for first-order force systems
with a bounded self-force density and a continuous stress whose divergence
is bounded.

The conditions (C1)\textendash (C5) concern the forces on subbodies
and do not prescribe the structure of the contact interactions. For
regular hyperstress fields, this structure on faces, edges and wedges
is determined in \cite{dIS97,dISM12,dIMS16}. In this sense, the measure-theoretic
approach and the approach in the spirit of Cauchy are complementary.

The same arguments apply when the velocity fields are replaced by
other generalized velocities, as in the stress theories of electrostatics
and magnetostatics \cite{GMS26a,GMS26b} and of $p$-form electrodynamics.
For example, for a charge system $\{Q_{\mathcal{P}}\}$ acting on
scalar potentials $\vph$, Theorem~\ref{thm:classical} with $\rthree$
replaced by $\reals$ states that a bounded volume charge density
$b$ and a continuous surface charge density $t(x,\v n)$ with a net
surface charge bounded by the volume are equivalent to
\[
Q_{\mathcal{P}}(\vph)=\int_{\mathcal{P}}\big(r\vph+\v P\cdot\nabla\vph\big)\dV,
\]
with a bounded free charge density $r$ and a continuous polarization
$\v P$ with bounded divergence. Then $t(x,\v n)=\v P(x)\cdot\v n$
and $b=r-\nabla\cdot\v P$, and the bound charge $-\nabla\cdot\v P$
is the Radon\textendash Nikodym derivative of minus the net surface
charge. The extension to manifolds requires replacing the balls in
(\ref{eq:pointwise}) by coordinate balls and the monomial fields
by their images under charts, and we do not pursue it here. Micromorphic
continua, whose equilibrium equations derive from the method of virtual
power, are a further example of generalized kinematics \cite{Des26,LSS26}.

\appendix

\section{Approximation of convex polyhedra\protect\label{app:polyhedra}}

In this appendix, we prove Lemma~\ref{lem:polyhedra}. We approximate
$\Pi$ from inside by convex subbodies whose boundaries coincide with
$\bdry\Pi$ away from the edges, and we control the area of the parts
of the boundaries that differ. The construction is a version, adapted
to the present purpose, of the approximation of convex bodies by smooth
convex bodies \cite[Sect.~3.4]{Sch14}.
\begin{proof}[Proof of Lemma~\ref{lem:polyhedra}]
\emph{Notation.} We write $\Pi$ in an irredundant form
\begin{equation}
\Pi=\bigcap_{k=1}^{m}\{x\mid\ell_{k}(x)\les0\}=\{x\mid\max_{k}\ell_{k}(x)\les0\},\label{eq:Pi}
\end{equation}
 where $\ell_{k}(x)=\v n_{k}\cdot x-c_{k}$ with unit vectors $\v n_{k}$,
so that the faces $\Pi_{k}=\Pi\cap H_{k}$, $H_{k}=\{\ell_{k}=0\}$,
are $2$-dimensional convex polygons and $\ell_{k}(x)=-\mathrm{dist}(x,H_{k})$
for $x\in\Pi$. The relative boundary $\bdry_{\mathrm{rel}}\Pi_{k}$
of $\Pi_{k}$ in $H_{k}$ is the union of the edges of $\Pi$ contained
in $\Pi_{k}$. Fix an interior point $x_{0}$ of $\Pi$, for instance
the center of a largest ball contained in $\Pi$, and let
\[
d=-\max_{k}\ell_{k}(x_{0})=\min_{k}\mathrm{dist}(x_{0},H_{k})=\mathrm{dist}(x_{0},\bdry\Pi)>0.
\]
 Finally, let
\begin{equation}
M=\max\{\abs{\v t(y,\v n)}\mid y\in\Pi,\ \v n\in S^{2}\},\label{eq:Mbound}
\end{equation}
 which is finite since $\v t$ is continuous and $\Pi\times S^{2}$
is compact.

\emph{Step 1. A smoothed maximum coordinate.} We first construct a
smooth convex function on $\reals^{m}$ that approximates the largest
coordinate. Let $\rho$ be a smooth nonnegative function on $\reals^{m}$,
supported in the cube $[-1,1]^{m}$, with $\int\rho=1$ and $\rho(-s)=\rho(s)$,
and for $\eps>0$, let $\rho_{\eps}(s)=\eps^{-m}\rho(s/\eps)$. For
$t\in\reals^{m}$, set
\begin{equation}
M_{\eps}(t)=\int_{\reals^{m}}\max_{j}(t_{j}-s_{j})\,\rho_{\eps}(s)\dee s.\label{eq:softmax}
\end{equation}
The function $M_{\eps}$ is smooth, being the convolution of a continuous
function with a smooth kernel of compact support, and it is convex,
being an average of the convex functions $t\mapsto\max_{j}(t_{j}-s_{j})$.
It has the following two properties.
\begin{enumerate}
\item[(a)] $\max_{j}t_{j}\les M_{\eps}(t)\les\max_{j}t_{j}+\eps$.
\item[(b)] If $t_{k}\ges t_{j}+2\eps$ for all $j\neq k$, then $M_{\eps}(t)=t_{k}$.
\end{enumerate}
For (a), the upper bound holds since $\abs{s_{j}}\les\eps$ on the
support of $\rho_{\eps}$. For the lower bound, fix $k$. Since $\int\rho_{\eps}=1$,
and since $\int s_{k}\rho_{\eps}(s)\dee s=0$ by the symmetry of $\rho$,
\[
M_{\eps}(t)\ges\int_{\reals^{m}}(t_{k}-s_{k})\,\rho_{\eps}(s)\dee s=t_{k}.
\]
 Taking the maximum over $k$ gives the lower bound. For (b), on the
support of $\rho_{\eps}$ we have $t_{k}-s_{k}\ges t_{j}+2\eps-s_{k}\ges t_{j}-s_{j}$,
so that the maximum in (\ref{eq:softmax}) is $t_{k}-s_{k}$, and
the same computation gives $M_{\eps}(t)=t_{k}$.

\emph{Step 2. Smooth convex subbodies in $\Pi$.} We now show that
the sublevel sets of a smoothed maximum of the functions $\ell_{k}$
are smooth convex subbodies in $\Pi$. For $0<\eps<d$, let
\begin{equation}
F_{\eps}(x)=M_{\eps}\big(\ell_{1}(x),\dots,\ell_{m}(x)\big),\qquad\mathcal{P}_{\eps}=\{x\mid F_{\eps}(x)\les0\}.\label{eq:Reps}
\end{equation}
The function $F_{\eps}$ is smooth and convex, as the composition
of a smooth convex function with an affine mapping. By (a), $F_{\eps}\ges\max_{k}\ell_{k}$,
hence $\mathcal{P}_{\eps}\subset\Pi$, and $F_{\eps}(x_{0})\les-d+\eps<0$.
If $\nabla F_{\eps}(x)=0$ at a point with $F_{\eps}(x)=0$, then,
by convexity, $x$ would be a minimum point of $F_{\eps}$, which
contradicts $F_{\eps}(x_{0})<0$. Hence, $\nabla F_{\eps}\neq0$ on
$\{F_{\eps}=0\}$, and by the implicit function theorem, $\mathcal{P}_{\eps}$
is a compact convex subbody in $\mathcal{O}$ with smooth boundary
$\bdry\mathcal{P}_{\eps}=\{F_{\eps}=0\}$ and outward unit normal
$\nabla F_{\eps}/\abs{\nabla F_{\eps}}$.

\emph{Step 3. The faces away from the edges.} We now show that $\bdry\mathcal{P}_{\eps}$
coincides with $\bdry\Pi$ away from the edges, with the same normals.
For a pair $j\neq k$, the restriction of $\ell_{j}$ to $H_{k}$
is affine. If $\v n_{j}\neq-\v n_{k}$, its gradient is the projection
of $\v n_{j}$ on $H_{k}$, of length $s_{jk}=\big(1-(\v n_{j}\cdot\v n_{k})^{2}\big)^{1/2}>0$,
and it vanishes on the line $L_{jk}=H_{k}\cap H_{j}$. Hence,
\[
-\ell_{j}(x)=s_{jk}\,\mathrm{dist}(x,L_{jk})\qquad\text{for }x\in\Pi_{k}.
\]
Let $z$ be the point of $L_{jk}$ nearest to $x\in\Pi_{k}$. The
segment from $x$ to $z$ lies in $H_{k}$. Either it leaves $\Pi_{k}$,
and then it meets $\bdry_{\mathrm{rel}}\Pi_{k}$, or $z\in\Pi_{k}\cap H_{j}$,
which is contained in $\bdry_{\mathrm{rel}}\Pi_{k}$ since $\ell_{j}$
takes positive values arbitrarily close to $z$ in $H_{k}$. In both
cases, $\mathrm{dist}(x,\bdry_{\mathrm{rel}}\Pi_{k})\les\abs{x-z}$,
and
\[
-\ell_{j}(x)\ges s_{jk}\,\mathrm{dist}(x,\bdry_{\mathrm{rel}}\Pi_{k})\qquad\text{for }x\in\Pi_{k}.
\]
If $\v n_{j}=-\v n_{k}$, then $-\ell_{j}$ is equal on $H_{k}$ to
the distance $w_{jk}>0$ between the parallel planes $H_{j}$ and
$H_{k}$. Let $s>0$ be the minimum of the $s_{jk}$ and let $w>0$
be the minimum of the $w_{jk}$ (if there are no such pairs, set $w=\infty$).
For $\eta>0$, consider the parts of the faces away from their edges,
\begin{equation}
G_{\eta}=\bigcup_{k=1}^{m}\{x\in\Pi_{k}\mid\mathrm{dist}(x,\bdry_{\mathrm{rel}}\Pi_{k})\ges\eta\}.\label{eq:Geta}
\end{equation}
By the two estimates above,
\begin{equation}
-\ell_{j}(x)\ges\kappa_{\eta}:=\min\{s\eta,w\}\qquad\text{for }x\in G_{\eta}\cap\Pi_{k},\ j\neq k.\label{eq:kappa}
\end{equation}
Now let $0<\eps<\min\{d,\kappa_{\eta}/3\}$, and let $x\in G_{\eta}\cap\Pi_{k}$.
Since $\abs{\nabla\ell_{j}}=1$, for $\abs{y-x}<\eps/2$ we have $\ell_{k}(y)>-\eps/2$
and $\ell_{j}(y)<-\kappa_{\eta}+\eps/2<-5\eps/2$ for $j\neq k$,
so that $\ell_{k}(y)-\ell_{j}(y)>2\eps$. By (b), $F_{\eps}=\ell_{k}$
on the ball of radius $\eps/2$ about $x$. Hence, $F_{\eps}(x)=0$,
so that $x\in\bdry\mathcal{P}_{\eps}$, and the outward normal of
$\bdry\mathcal{P}_{\eps}$ at $x$ is $\v n_{k}$. We conclude that
\begin{equation}
G_{\eta}\subset\bdry\Pi\cap\bdry\mathcal{P}_{\eps},\label{eq:Ginboth}
\end{equation}
and that the outward normals of $\bdry\Pi$ and $\bdry\mathcal{P}_{\eps}$
coincide on $G_{\eta}$.

\emph{Step 4. Area estimates.} We now show that the parts of $\bdry\Pi$
and of $\bdry\mathcal{P}_{\eps}$ near the edges have small area.
We denote area by $\mathcal{H}^{2}$. For a point of the convex polygon
$\Pi_{k}$, the distance to $\bdry_{\mathrm{rel}}\Pi_{k}$ is the
smallest of its distances to the lines containing the sides of $\Pi_{k}$.
The set of points of $\Pi_{k}$ at distance less than $\eta$ from
such a line is swept by chords parallel to the line, each of length
at most $\mathrm{diam}\,\Pi_{k}$, where $\mathrm{diam}\,Q=\sup\{\abs{x-y}\mid x,y\in Q\}$
denotes the diameter of a set $Q$. Its area is at most $\eta\,\mathrm{diam}\,\Pi_{k}$.
Summing over the sides and the faces,
\begin{equation}
\mathcal{H}^{2}(\bdry\Pi\setminus G_{\eta})\les c\,\eta,\qquad c=\sum_{k}N_{k}\,\mathrm{diam}\,\Pi_{k},\label{eq:collar}
\end{equation}
where $N_{k}$ is the number of sides of $\Pi_{k}$. Next, the nearest-point
projection $\pi\from\rthree\to\mathcal{P}_{\eps}$ onto the closed
convex set $\mathcal{P}_{\eps}$ is Lipschitz with constant $1$.
It maps $\bdry\Pi$ onto a set containing $\bdry\mathcal{P}_{\eps}$.
Indeed, for $y\in\bdry\mathcal{P}_{\eps}$ with outward normal $\v n$,
the ray $\{y+\tau\v n\mid\tau\ges0\}$ meets $\bdry\Pi$, since $y\in\Pi$
and $\Pi$ is bounded, and every point of the ray is projected on
$y$. Since a Lipschitz mapping with constant $1$ does not increase
$\mathcal{H}^{2}$ \cite[Sect.~2.4]{EG92},
\begin{equation}
\mathcal{H}^{2}(\bdry\mathcal{P}_{\eps})\les\mathcal{H}^{2}(\bdry\Pi).\label{eq:monotone}
\end{equation}
By (\ref{eq:Ginboth}), (\ref{eq:monotone}) and (\ref{eq:collar}),
\begin{align*}
\mathcal{H}^{2}(\bdry\mathcal{P}_{\eps}\setminus G_{\eta}) & =\mathcal{H}^{2}(\bdry\mathcal{P}_{\eps})-\mathcal{H}^{2}(G_{\eta})\\
 & \les\mathcal{H}^{2}(\bdry\Pi)-\mathcal{H}^{2}(G_{\eta})=\mathcal{H}^{2}(\bdry\Pi\setminus G_{\eta})\les c\,\eta.
\end{align*}

\begin{detailsbox}

\subsection*{Details on Step 4}

\emph{The area near the sides of a face.} Let $Q$ be a convex polygon.
For $x\in Q$, the distance to the relative boundary of $Q$ equals
the distance to the complement of $Q$ in its plane. The complement
is the union of the open half-planes bounded by the lines $L$ containing
the sides, and the distance is the smallest of the distances to these
lines. Let $\v u$ be the unit normal to $L$ in the plane of $Q$
pointing into $Q$. We use coordinates $(\sigma,\tau)$ in this plane,
where $\sigma$ is the coordinate along $L$ and $\tau$ is the distance
from $L$, so that $Q$ lies in $\{\tau\ges0\}$ and the area element
is $\dee{\sigma}\dee{\tau}$. For each $\tau$, the chord $Q\cap(L+\tau\v u)$
is a segment of length at most $\mathrm{diam}\,Q$. By Fubini's theorem,
\[
\mathcal{H}^{2}\big(\{x\in Q\mid\mathrm{dist}(x,L)<\eta\}\big)=\int_{0}^{\eta}\mathcal{H}^{1}\big(Q\cap(L+\tau\v u)\big)\dee{\tau}\les\eta\,\mathrm{diam}\,Q.
\]

\emph{The nearest-point projection.} For a closed convex set $C$,
the nearest point $\pi(p)$ of $C$ to a point $p$ is characterized
by
\[
(p-\pi(p))\cdot(z-\pi(p))\les0\qquad\text{for all }z\in C.
\]
 For two points $p$ and $p'$, the characterization applied to $p'$
reads
\[
(p'-\pi(p'))\cdot(z'-\pi(p'))\les0\qquad\text{for all }z'\in C.
\]
 Taking $z=\pi(p')$ in the first inequality and $z'=\pi(p)$ in the
second, we obtain
\[
(p-\pi(p))\cdot(\pi(p')-\pi(p))\les0,\qquad(p'-\pi(p'))\cdot(\pi(p)-\pi(p'))\les0.
\]
 Adding the two inequalities gives
\[
\abs{\pi(p)-\pi(p')}^{2}\les(p-p')\cdot(\pi(p)-\pi(p')),
\]
 and the Cauchy\textendash Schwarz inequality gives $\abs{\pi(p)-\pi(p')}\les\abs{p-p'}$.
For $y\in\bdry\mathcal{P}_{\eps}$ with outward normal $\v n$, the
tangent plane at $y$ supports the convex set $\mathcal{P}_{\eps}$,
that is, $(z-y)\cdot\v n\les0$ for all $z\in\mathcal{P}_{\eps}$.
For $p=y+\tau\v n$ with $\tau\ges0$, we obtain $(p-y)\cdot(z-y)\les0$,
and the characterization gives $\pi(p)=y$. The ray starts at $y\in\Pi$
and leaves the bounded set $\Pi$, and by connectedness it meets $\bdry\Pi$.

\emph{The subtraction of areas.} The set $G_{\eta}$ is a finite union
of closed sets, and it is contained in $\bdry\mathcal{P}_{\eps}$
by (\ref{eq:Ginboth}). Hence, $\mathcal{H}^{2}(\bdry\mathcal{P}_{\eps}\setminus G_{\eta})=\mathcal{H}^{2}(\bdry\mathcal{P}_{\eps})-\mathcal{H}^{2}(G_{\eta})$,
and similarly for $\bdry\Pi$. The area of a smooth or polyhedral
surface coincides with its $\mathcal{H}^{2}$ measure.

\end{detailsbox}

\emph{Step 5. Conclusion.} We now show (\ref{eq:polyhedra}). Denote
by $\v n$ the outward normal of $\bdry\mathcal{P}_{\eps}$. By Step
3, $G_{\eta}$ is contained in both boundaries, and the normals of
$\bdry\Pi$ and $\bdry\mathcal{P}_{\eps}$ coincide on $G_{\eta}$.
Hence, the contributions of $G_{\eta}$ to the net surface forces
on $\mathcal{P}_{\eps}$ and on $\Pi$ are equal, and they cancel
in the difference of the two net surface forces. The remaining parts
of the two boundaries are $\bdry\mathcal{P}_{\eps}\setminus G_{\eta}$
and $\bdry\Pi\setminus G_{\eta}$. On them, $\abs{\v t}\les M$, where
$M$ is the bound (\ref{eq:Mbound}) of the traction on $\Pi\times S^{2}$.
Using Step 4, we obtain
\begin{multline*}
\Big|\int_{\bdry\mathcal{P}_{\eps}}\v t(y,\v n(y))\dA(y)-\sum_{k}\int_{\Pi_{k}}\v t(y,\v n_{k})\dA(y)\Big|\\
\les M\big(\mathcal{H}^{2}(\bdry\mathcal{P}_{\eps}\setminus G_{\eta})+\mathcal{H}^{2}(\bdry\Pi\setminus G_{\eta})\big)\les2Mc\,\eta.
\end{multline*}
 Applying (T3) to the subbody $\mathcal{P}_{\eps}\subset\Pi\subset\mathcal{O}$
and using $V(\mathcal{P}_{\eps})\les V(\Pi)$, we obtain
\[
\Big|\sum_{k}\int_{\Pi_{k}}\v t(y,\v n_{k})\dA(y)\Big|\les K\,V(\Pi)+2Mc\,\eta.
\]
 Since $\eta>0$ is arbitrary, (\ref{eq:polyhedra}) follows.
\end{proof}

\section*{Acknowledgment}

This note was formulated with the support of artificial intelligence
systems. Claude Opus 5.5, Claude Opus 5.6 and Claude Fable 5.2 (Anthropic)
contributed to the development of the arguments, to the comparison
of the results with the literature, to the verification of bibliographic
data and to the preparation of the manuscript. The authors verified
independently all the parts of the note and assume full responsibility
for it.

\end{document}